\documentclass[number,preprint,3p]{elsarticle}

\usepackage{color}
\usepackage{graphicx}
\usepackage{subcaption}
\usepackage[ruled,vlined]{algorithm2e}
\usepackage{bm}
\usepackage[colorlinks]{hyperref}
\usepackage{amsmath,amssymb,amsthm,mathtools}
\usepackage{booktabs,multirow,float,lineno}
\usepackage{caption}
\usepackage{titlesec}
\titlespacing*{\section}{0pt}{8pt}{2pt}
\titlespacing*{\subsection}{0pt}{6pt}{2pt}
\titlespacing*{\subsubsection}{0pt}{4pt}{2pt}
\usepackage{amssymb}
\usepackage{enumitem}
\usepackage{dsfont}
\usepackage{dirtytalk}
\usepackage{url}
\usepackage{epstopdf}
\usepackage{tcolorbox}
\usepackage{tablefootnote}
\usepackage[perpage]{footmisc}
\usepackage{bbm}
\usepackage{changepage}
\usepackage{tikz}

\def\tr{^\intercal}

\newcommand{\Prob}[1]{\mathbb{P}\left(#1\right)}
\newcommand{\E}[1]{\mathbb{E}\left[#1\right]}
\newcommand{\var}[1]{\mathbb{V}\text{ar}\left[#1\right]}

\newcommand{\corr}[1]{\mathbb{C}\text{orr}\left[#1\right]}

\gdef\urlauthor#1#2{\g@addto@macro\@elsuads{\let\corref\@gobble
\def\@@tmp{#1}\raggedright\eadsep
{\ttfamily\url{\expandafter\strip@prefix\meaning\@@tmp}}\space(#2)
\def\eadsep{\unskip,\space}}
}
\gdef\emailauthor#1#2{\stepcounter{ead}
\g@addto@macro\@elseads{\raggedright
\let\corref\@gobble\def\@@tmp{#1}
\eadsep{\ttfamily\href{mailto:\expandafter\strip@prefix\meaning\@@tmp}{\expandafter\strip@prefix\meaning\@@tmp}}
(#2)\def\eadsep{\unskip,\space}}
}
\makeatother
\biboptions{numbers,sort&compress,square}
\journal{arXiv}

\begin{document}
    \begin{frontmatter}
        \renewcommand{\thefootnote}{\fnsymbol{footnote}}
        \title{Reliability-based redundancy factor and cascade dynamics \\in structural system reliability}
        \author[1]{Dongkyu Lee\footnotemark[1]}
        \author[1]{Marco Broccardo\footnotemark[1]}
        \address[1]{Department of Civil, Environmental and Mechanical Engineering, University of Trento, Trento, Italy}
        \footnotetext[1]{Corresponding authors: \href{mailto: dongkyu.lee@unitn.it}{dongkyu.lee@unitn.it} (D. Lee), \href{mailto: marco.broccardo@unitn.it}{marco.broccardo@unitn.it} (M. Broccardo)}
        \begin{abstract}
            Component-level verification in current design codes cannot guarantee the intended target reliability of structural systems. To account for system effects, this paper first evaluates the system reliability index using resistances calibrated to the target component reliability. Inverse calibration then adjusts these resistances until the same target is achieved at the system level, thereby determining the reliability-based redundancy factor. The effects of system topology, probability distributions, resistance correlation, component ductility, and load eccentricity are assessed in various non-redistributive systems along with original and rotatable Daniels systems. In brittle Daniels systems, the non-monotonic reliability behavior with increasing resistance variability is explained by a transition in the governing failure mechanism. However, the reliability-based redundancy factor still cannot fully characterize partial collapse and damage accumulation before terminal failure. The failure propagation and intermediate damage analyses demonstrate that systems calibrated to the same target reliability can exhibit substantially different intermediate damage probabilities. These findings highlight that resistance calibration must be supplemented by intermediate collapse process descriptions for comprehensive structural system safety beyond terminal failure alone.
        \end{abstract}
    \end{frontmatter}

    \section{Introduction}
    \noindent Current design codes, such as the Eurocodes and Italian building codes (NTC 2018 \cite{ministero2018norme}), primarily rely on a component-based reliability framework. Within this paradigm, design verifications ensure that individual components satisfy prescribed target reliability indices associated with various failure modes, such as bending or shear. However, the component-level formulation is limited in controlling the target reliability of structural systems \cite{hendawi1994system, vrouwenvelder2024reliability, kohler2025codes}. System failure mechanisms are governed not only by component safety, but also by common-source effects, resistance correlations, system topology, and load redistribution following component failures \cite{gharaibeh2002reliability, der2005first, song2021structural}. This limitation in current code provisions leads to the \textbf{code paradox}, in which systems satisfying the same component-level standards may deviate from the intended target \cite{frangopol2019bridge}. This motivates the necessity for system-dependent reliability calibration.

    Although system redundancy and structural ductility are inherently assumed to enhance system reliability beyond that of individual components, this premise does not universally hold. In series systems (e.g., statically determinate structures), for example, the failure of a single component directly triggers the system failure. In redundant systems with brittle components, a component failure may trigger load redistribution to surviving members, thereby initiating a cascading failure along different failure paths \cite{lee2011risk, song2021structural, kwon2023system}. Such redistribution-driven mechanisms complicate system reliability assessment because the relevant limit-state function depends on which components have failed, yielded, or remain active \cite{dey1998ductile}. Component-level verification cannot guarantee the attainment of the intended system-level reliability or collapse behavior \cite{beck2025optimal, beck2025structural}.

    In principle, the code paradox can be addressed by adopting structural system reliability assessment in the design process. However, it is challenging to make a fully system-level reliability format compatible with current standard practices, which are organized around component-level checks and partial safety factors. Recent studies focusing on reliability-based calibration demonstrate that partial factors can be systematically used to achieve the target reliability within existing design formats \cite{fischer2019optimal,byun2023s}. For example, Franchin and Noto \cite{franchin2023reliability} calibrate load- and resistance-side partial factors for seismic design and assessment within the Eurocode 8 framework. For structural systems, Frangopol et al. \cite{frangopol2019bridge} formulated a reliability-based redundancy factor $\smash{\eta_R}$ to adjust the component resistance required to attain a target system reliability in idealized bridge-system models. The behavior of $\smash{\eta_R}$ has been investigated according to load variability, resistance variability, resistance correlation, and the number of components \cite{gollwitzer1990reliability, frangopol2019bridge}. Teichgr{\"a}ber et al. \cite{teichgraber2023generalized} investigated probabilistic actions, material behavior, resistance correlation, and unequal load sharing using generalized Daniels systems, and calibrated another system-dependent partial safety factor.

    Building on these previous studies, this paper evaluates the system reliability index $\smash{\beta_s}$, and calibrates the component resistances to quantify $\smash{\eta_R}$ in various structural systems. Specifically, the adjustment is determined through inverse calibration, in which component resistances are iteratively scaled until $\smash{\beta_s}$ reaches the target. The framework is adopted for non-redistributive and Daniels systems \cite{daniels1945statistical}, and it identifies the effects of topology (e.g., series, parallel, and mixed systems), probability distributions, statistical dependence, component ductility, and load redistribution within various reliability-based settings.

    However, $\smash{\beta_s}$ and $\smash{\eta_R}$ provide limited information on how damage accumulates before system failure \cite{frangopol1987effects, ghosn2010redundancy}. In structural systems involving load-sharing, component interactions, or damage accumulation, the dominant limit-state functions may vary depending on the surviving components \cite{yang2005semi}. Therefore, systems with the same $\smash{\beta_s}$ may still differ in terms of damage initiation, intermediate damage accumulation, and the collapse process \cite{baker2008assessment}. To this end, this paper distinguishes three complementary aspects of structural system safety: $\smash{\beta_s}$, $\smash{\eta_R}$, and the intermediate collapse process (e.g., the governing order statistic, the cascade size, the load-conditioned cumulative damage). The Daniels system \cite{daniels1945statistical} provides an interpretable benchmark for examining these quantities under sequential failure and redistribution \cite{stahl1984fatigue, gollwitzer1990reliability, song2021structural}. By combining inverse calibration with these collapse-process descriptors, the proposed framework clarifies not only the component resistance to satisfy the target $\smash{\beta_s}$, but also the system collapse process under varying redistribution and ductility conditions.

    The paper is structured as follows. Section~\ref{sec2} formulates the reliability-based redundancy factor and presents the system reliability models used for inverse calibration. In Section~\ref{sec3}, the redundancy factors of benchmark non-redistributive systems and Daniels systems are evaluated. Section~\ref{sec4} investigates the intermediate collapse process through partial collapse cascade statistics and load-conditioned cumulative damage. Finally, Section~\ref{sec5} summarizes the main findings and discusses future extensions.

    \section{Reliability-based redundancy framework and system models}\label{sec2}
    \subsection{Definition of redundancy factor}\label{sec21}
    \noindent Within a reliability-based design framework, structural design can be formulated as an optimization problem aimed at determining the minimum resistance required to achieve the target component reliability. For a given component subjected to a stochastic load, the boundary between the safe and failure states is defined through the corresponding component safety margin $g_c(R,P)=R-P$, where the random variable $P$ denotes the load acting on the component, and the random variable $R$ denotes the component resistance. The two variables are assumed to be statistically independent, and their probabilistic descriptions vary depending on the characteristics of the load and the structure. Based on $g_c$ defined above, the component reliability index $\smash{\beta_c}$ is calculated as
    \begin{equation}\label{Eq1}
    \beta_c = -\Phi^{-1}(\Prob{g_c(R,P)\le0}),
    \end{equation}
    where $\Phi^{-1}(\cdot)$ denotes the inverse cumulative distribution function (CDF) of the standard Gaussian distribution. When both $P$ and $R$ follow Gaussian or lognormal distributions, the closed-form solutions for $\smash{\beta_c}$ are given analytically as
    \begin{gather}
    \left(\beta_c\right)_\text{Gaussian} = \frac{\E{R}-\E{P}}{\sqrt{\sigma_R^2+\sigma_P^2}},
    \label{Eq2}\\
    \left(\beta_c\right)_\text{Lognormal} = \frac{\ln{\left(\frac{\E{R}\sqrt{1+\delta[P]^2}}{\E{P}\sqrt{1+\delta[R]^2}}\right)}}{\sqrt{\ln\left[(1+\delta[R]^2)(1+\delta[P]^2)\right]}},
    \label{Eq3}
    \end{gather}
    where $\E{P}$ and $\E{R}$ denote the means of the load and the resistance, $\delta[P]$ and $\delta[R]$ are their coefficients of variation (CVs), and $\sigma_P=\E{P}\delta[P]$ and $\sigma_R=\E{R}\delta[R]$ are their standard deviations. While closed-form expressions are restricted to Gaussian or lognormal distributions, numerical or approximate reliability methods, such as the First-Order Reliability Method (FORM), may be required for other distributional assumptions \cite{hasofer1974exact,rackwitz1978structural,der2022structural}. Within the component-level reliability framework, the load is assumed to be governed by unpredictable environmental conditions, while resistance variability accounts for material and modeling uncertainties. With the given $\E{P}$, $\delta[P]$, and $\delta[R]$, $\E{R}$ is calculated such that the resulting $\smash{\beta_c}=\smash{\bar{\beta}}$, where $\smash{\bar{\beta}}$ is the target reliability index.

    In contrast, the reliability of structural systems (e.g., bridges, buildings) must be defined with respect to system failure events, where the structure can no longer perform the intended function, rather than the failure of individual components. Structural systems are therefore modeled as $N$ components with the resistance set $\mathbf{R}=\{R_1,\ldots,R_N\}$ subjected to the load set $\mathbf{P}=\{P_1,\ldots,P_N\}$, where $R_i$ and $P_i$ represent the resistance and load of component $i\in[1,N]$, respectively. Unlike $g_c$, the system limit-state function (LSF), $g_s(\mathbf{R},\mathbf{P})$, depends not only on the probabilistic characteristics of loads and resistances, but also on structural interactions arising from system topology, load redistribution, and statistical dependence among resistances. As a result, even when a structural system is designed such that $\smash{\beta_c}=\smash{\bar{\beta}}$ for all components, the resulting system reliability index, defined as $\beta_s=-\Phi^{-1}(\Prob{g_s(\mathbf{R},\mathbf{P})\le0})$, may deviate from $\smash{\bar{\beta}}$. To bridge the gap between component-level design and system safety requirements, a reliability-based redundancy factor \cite{frangopol2019bridge} is introduced, enforcing $\beta_s=\bar\beta$ through inverse calibration. Unless otherwise specified, all components are assumed to be statistically identical, such that the system-calibrated component mean resistance is denoted by $\E{R_s}$.

    The redundancy factor $\smash{\eta_R}$ is defined as the ratio of $\E{R_s}$ to $\E{R}$ as
    \begin{equation}\label{Eq04}
    \eta_R=\frac{\E{R_s}}{\E{R}}.
    \end{equation}
    For a non-uniform resistance profile, as in the equal reliability design (ERD), all component means are scaled by the common $\smash{\eta_R}$ while preserving the relative proportions, such that $E[R_{s,i}]=\smash{\eta_R}E[R_i]$ for all $i$. Although current design specifications incorporate structural redundancy on the load side of the design equation as a multiplier to the factored loads (e.g., $\smash{\eta_R}\sum_i{\gamma_iQ_i}\le\phi R_n$) \cite{aashto2024bridge}, this paper adopts a resistance-side representation as $\sum_i{\gamma_iQ_i}\le\phi R_n/\smash{\eta_R}$ with partial load factors $\gamma_i$, design load effects $Q_i$, nominal resistance $R_n$, and resistance factor $\phi$. Herein, unlike the stochastic load $P$ used in the reliability formulation, load uncertainty is translated into $\sum_i\gamma_iQ_i$ within the design code context. Accordingly, $\smash{\eta_R}$ acts as a system-dependent resistance factor that calibrates the design resistance to achieve $\beta_s=\bar\beta$. Specifically, $\smash{\eta_R}<1$ indicates that proportionally lower component mean resistances are sufficient to achieve the target system reliability due to inherent system redundancy, whereas $\smash{\eta_R}>1$ implies that proportionally higher component mean resistances are required to compensate for system fragility. The approach is consistent with the conceptual framework of structural design codes, which distinguish between failure modes and structural robustness through specific partial factors.

    \subsection{Hierarchy of structural systems}\label{sec22}
    \noindent Structural redundancy is mainly dominated by system topology and load redistribution governed by component ductility. To this end, systems are modeled to isolate the effects of topology, redistribution, and ductility. First, idealized system configurations are introduced without load redistribution, thereby isolating the influence of system topology. The Daniels system then introduces equal-load-sharing and component ductility \cite{daniels1945statistical, gollwitzer1990reliability}. Finally, the rotatable Daniels system incorporates asymmetric redistribution and resistance allocation under eccentric loading.

    \subsubsection{Topology-only systems without load redistribution}\label{sec221}
    \noindent Without load redistribution, structural systems can be idealized by representing the system failure event as a logical combination of component failure events. Under the idealization, system failure is governed solely by topology-driven failure logic, such as the union or intersection of component failures. As idealized cases, a statically determinate truss may be represented by a series system when the failure of any critical component causes system failure, whereas a highly redundant cable-stayed bridge may be approximated by a parallel system when alternative load paths remain available after individual component failures. With regard to $\smash{\beta_s}$, series and parallel systems correspond to the theoretical bounds on other systems with the identical component set.

\begin{figure}[htbp]
    \centering
    \includegraphics[width=1\textwidth]{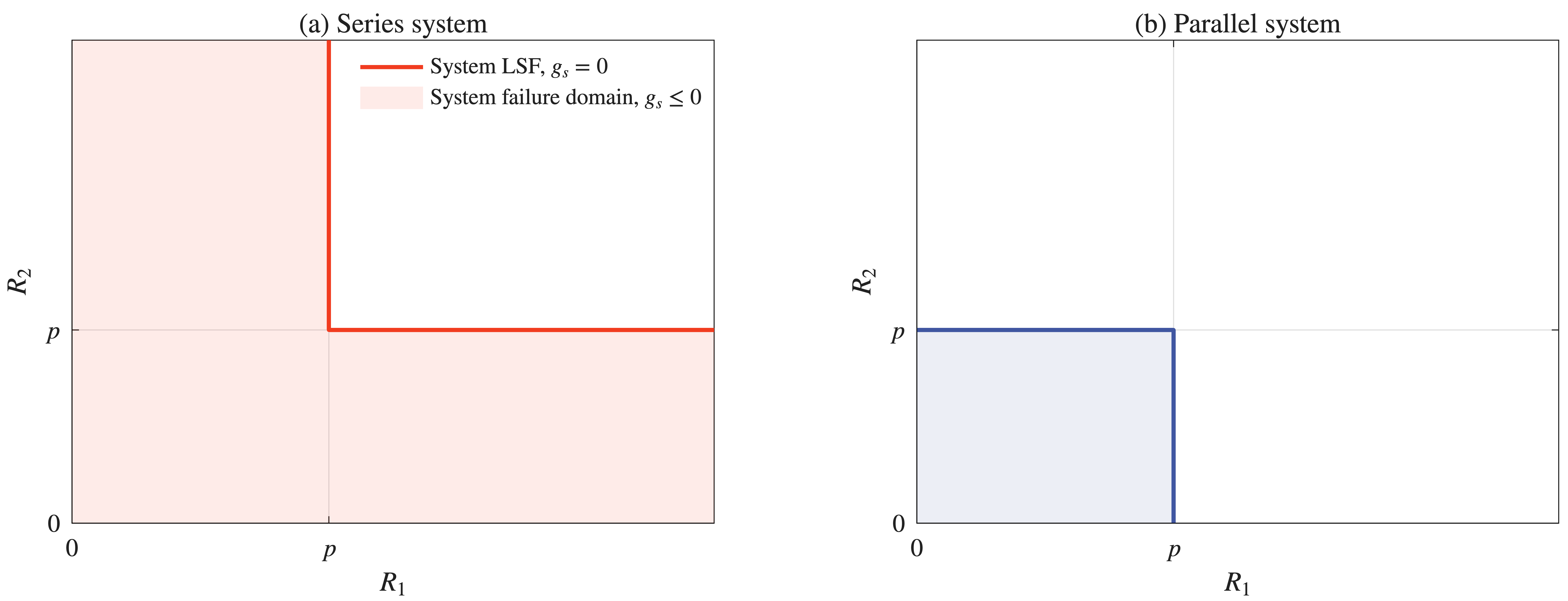}
    \caption{Conditional failure domains of (a) two-component series and (b) two-component parallel systems in the $(R_1,R_2)$ space for $P_1=P_2=p$.}
    \label{Fig1}
    \end{figure}

    In this paper, $R_i$ for all $i$ are set to have the same $\E{R}$ and $\delta[R]$, and all components are subjected to the same load, $P_i=P$. Fig.~\ref{Fig1} shows the system LSFs and the conditional failure domains of the two-component series and parallel systems in the $(R_1,R_2)$ space, conditioned on a given $P=p$, $\{g_s(\mathbf{R},P)\le0|P=p\}$. By generalizing the reliability indices of series and parallel systems, the reliability index of a mixed system can be modeled through hierarchical compositions of the $\min(\cdot)$ and $\max(\cdot)$ operators \cite{lee2025efficient}, as
    \begin{equation}\label{Eq4}
    \begin{split}
    \left(\beta_s\right)_\text{mixed} &=-\Phi^{-1}\left(\Prob{\max_k{[\min_{i\in S_k}{[g_c(R_i,P_i)]}]}\le0}\right)\\
    &=-\Phi^{-1}\left(\Prob{\min_l{[\max_{i\in P_l}{[g_c(R_i,P_i)]}]}\le0}\right),
    \end{split}
    \end{equation}
    where $S_k$ and $P_l$ denote the $k^\text{th}$ series subsystem and the $l^\text{th}$ parallel subsystem, respectively.

    \subsubsection{Equal-load-sharing Daniels system with redistribution and ductility}\label{sec222}
\begin{figure}[!tbp]
    \centering
    \includegraphics[width=.75\textwidth]{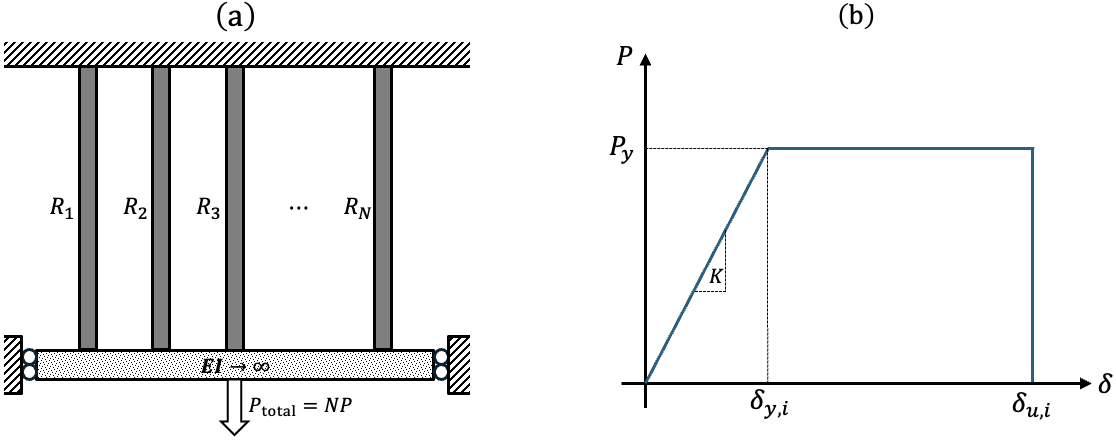}
    \caption{Conceptual illustration of (a) an $N$-component equal-load-sharing Daniels system, and (b) piecewise linear elasto-plastic behavior for each component with abrupt failure.}
    \label{Fig2}
    \end{figure}

    \noindent To examine the effect of load redistribution on redundancy factors, the equal-load-sharing Daniels system is adopted as a benchmark model for structural system reliability as shown in Fig.~\ref{Fig2}(a) \cite{daniels1945statistical,gollwitzer1990reliability,song2003bounds}. The system is subjected to a monotonically increasing total load $P_\text{total}$, and system failure is defined as the loss of static equilibrium, i.e., the state in which the system can no longer sustain $P_\text{total}$. In Section \ref{sec4}, the loss of equilibrium triggers an irreversible terminal cascade, which is completed only if no more load-carrying components remain. That is, in the context of the adopted loading and redistribution rule, all-component failure is equivalent to system failure.

    For a consistent comparison with non-redistributive benchmark systems under the same loading level, the total load is set with $P_{\text{total}} = NP$. The Daniels system reliability index $\left(\beta_s\right)_\text{Daniels}$ is then evaluated from the system failure probability as
    \begin{equation}\label{Eq5}
    \left(\beta_s\right)_\text{Daniels}=-\Phi^{-1}(\Prob{R_\text{sys}-P_\mathrm{total}\le0}),
    \end{equation}
    where $R_\text{sys}$ denotes the Daniels system resistance, governed by the component constitutive behavior and ductility.

    As components reach their limit-state boundary, $g_c(R_i,P_i)=0$, under increasing load, the constitutive behavior governs the load redistribution. Herein, each component is modeled by an elastic-perfectly plastic load-displacement relationship with an ultimate drop, which enables a unified treatment of brittle and ductile system behavior as shown in Fig.~\ref{Fig2}(b). To describe the component failure behavior, the ductility coefficient of component $i$ is defined as
    \begin{equation}\label{Eq6}
    \mu_i=\frac{\delta_{u,i}}{\delta_{y,i}},
    \end{equation}
     where $\delta_{y,i}$ and $\delta_{u,i}$ denote the yield and ultimate displacements, respectively. The case $\mu_i=1$ corresponds to perfectly brittle behavior, while larger $\mu_i$ indicate increasing ductility. The limit $\mu_i\to\infty$ recovers the ideal elastic-perfectly plastic response.

    Assuming that the stiffness $K$ and displacement of all components are identical, the load is (re-)distributed equally among elastic components, while yielded components retain their individual plateau resistances. Subsequent load increments are accommodated by the remaining elastic components until further yielding or ultimate failure occurs. $R_\text{sys}$ is then characterized for the following four cases:

    \begin{enumerate}[leftmargin=1.5em]
    \item Perfectly brittle case ($\mu_i=1$): A component loses its resistance immediately upon the failure. If the $i$ weakest components have failed, the applied load is equally shared among the remaining $(N-i)$ components. Right before the failure of the $i^\text{th}$ weakest component, the applied load is carried by $(N+1-i)$ components. The system resistance is defined as the maximum equilibrium load during the sequence of abrupt failures, which can be expressed as
    \begin{equation}\label{Eq7}
    \left(R_\text{sys}\right)_\text{brittle}=\max_{i\in[1,N]}\left[(N-i+1)R_{(i)}\right],
    \end{equation}
    where $R_{(i)}$ denotes the $i^\text{th}$ order statistic of $R_i$ such that $R_{(1)}\le R_{(2)}\le\dots\le R_{(N)}$ \cite{gollwitzer1990reliability}. The resistance-controlling index, $k^*=\arg\max_{i\in[1,N]}(N-i+1)R_{(i)}$, identifies the stage of the ordered failure sequence at which the system attains the peak resistance. Eq.~\eqref{Eq7} enables a computationally inexpensive evaluation of $\left(R_\text{sys}\right)_\text{brittle}$ by sorting component resistances. Although the distribution of $\left(R_\text{sys}\right)_\text{brittle}$ does not admit a closed-form expression, asymptotic approximations for $N\gg1$ have been developed in \cite{daniels1945statistical, gollwitzer1990reliability}. 

    \item Ideally ductile case ($\mu_i\to\infty$): Yielded components sustain their full yield resistance, while additional load is accommodated through redistribution among the remaining components. Accordingly, the system resistance is defined as the sum of individual resistances, i.e.,
    \begin{equation}\label{Eq8}
    \left(R_\text{sys}\right)_\text{ductile}=\sum_{i=1}^NR_i.
    \end{equation}

    \item Binary-ductility case ($\mu_i \in \{1, \infty\}$): This model considers a system with $N_b$ perfectly brittle and $N_d$ ideally ductile components, such that $N_b+N_d=N$. The system resistance at the $i^{\text{th}}$ brittle component's failure, $\smash{R_{\text{sys}}^{(i)}}$, is given by
    \begin{equation}\label{Eq9}
    R_\text{sys}^{(i)}=(N_b-i+1)R_{b,(i)}+\sum_{j=1}^{N_d}\min(R_{b,(i)},R_{d,j}),
    \end{equation}
    where $\smash{R_{b,(i)}}$ is the $i^\text{th}$ order statistic of the brittle component resistances and $\smash{R_{d,j}}$ is the resistance of ductile component $j\in[1,N_d]$. The system resistance is defined as the maximum peak value of $\smash{R_\text{sys}^{(i)}}$ for $i\in[1,N_b]$, including the case where all brittle components fail and all ductile components yield, as
    \begin{equation}\label{Eq10}
    \left(R_\text{sys}\right)_\text{binary}=\max\left(\max_{i\in[1,N_b]}{\left(R_\text{sys}^{(i)}\right)},\sum_{j=1}^{N_d}R_{d,j}\right).
    \end{equation}

    \item General case with finite ductility ($1 \le\mu_i < \infty$): The resistance of a general system is evaluated through a displacement-controlled analysis with a uniform displacement $\delta$ across all components. The system resistance is obtained from the peak of total resisting forces as
    \begin{equation}\label{Eq11}
    \left(R_\text{sys}\right)_\text{general}=\max_{\delta\ge 0}\sum_{i=1}^{N}F_i(\delta),
    \end{equation}
    where $F_i(\delta)$ denotes the resisting force of the $i^\text{th}$ component, which is modeled as
    \begin{equation}\label{Eq12}
    F_i(\delta)=\begin{cases}K\delta,&0\le\delta<\delta_{y,i},\\K\delta_{y,i},&\delta_{y,i}\le\delta<\delta_{u,i},\\0,&\delta_{u,i}\le\delta.\end{cases}
    \end{equation}

    While $\smash{\left(R_{\text{sys}}\right)_{\text{general}}}$ can be computed via a fine-grid sweep of $\delta$, the procedure is simplified by evaluating the piecewise-linear response at the critical event displacements $\smash{\{\delta_{y,i},\delta_{u,i}\}}$ for $i\in[1,N]$, including the left-hand limits of $\delta_{u,i}$. The displacement-controlled Daniels system analysis is flexible enough to accommodate arbitrary mixtures of component ductility. By assigning member-specific $\mu_i$ within Eq.~\eqref{Eq12}, the system resistance can be consistently evaluated, ensuring the model's applicability to diverse structural configurations.
    \end{enumerate}

\begin{figure}[htbp]
    \makebox[\linewidth][c]{\includegraphics[width=1.1\linewidth]{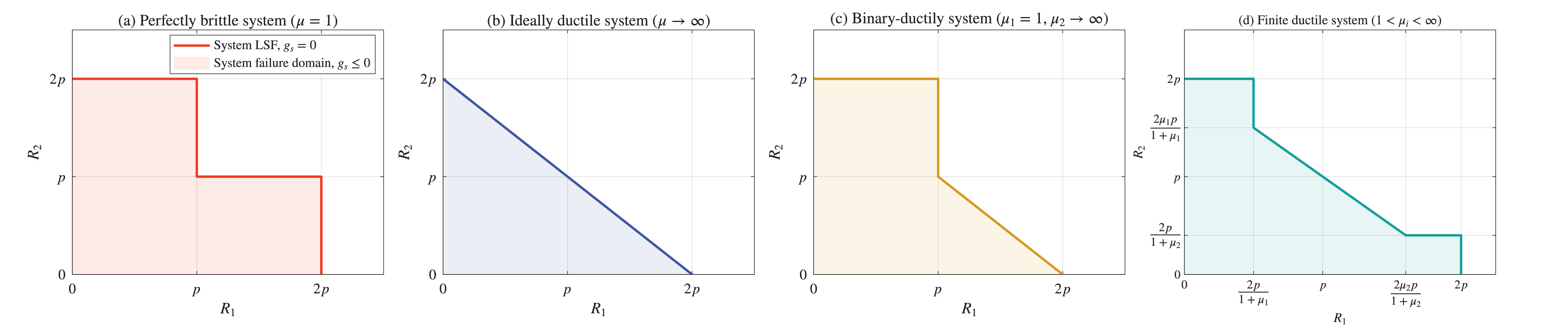}}
    \caption{Conditional failure domains for two-component Daniels systems in the $(R_1,R_2)$ space for a given $P_\mathrm{total}=2p$: (a) perfectly brittle case, (b) ideally ductile case, (c) binary-ductility case, and (d) finite-ductility case.}
    \label{Fig3}
    \end{figure}

\begin{figure}[htbp]
    \makebox[\linewidth][c]{\includegraphics[width=1.1\linewidth]{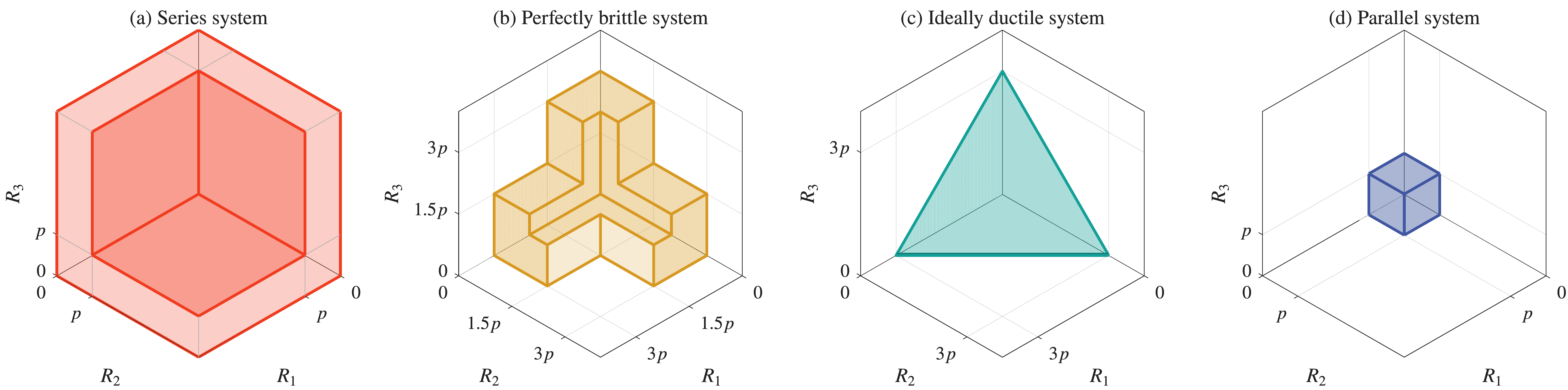}}
    \caption{Conditional failure domains for three-component systems in the $(R_1,R_2,R_3)$ space for a given $P_\mathrm{total}=3p$: (a) series system, (b) perfectly brittle system, (c) ideally ductile system, and (d) parallel case.}
    \label{Fig4}
    \end{figure}

    Fig.~\ref{Fig3} visualizes the failure domains of two-component Daniels systems for the above-mentioned four cases. While the failure domains of the non-redistributive system are determined by the system topology as shown in Fig.~\ref{Fig1}, $\mu$ in Daniels systems governs the geometry of system failure domains. In terms of the hierarchical relationship among failure domains, the series and parallel systems in Fig.~\ref{Fig1} constitute the global bounds for Daniels systems. For a given component set, the failure domain of the equal-load-sharing Daniels system is contained within the envelope defined by the series system (i.e., outer bound) and the parallel system (i.e., inner bound). Within the global envelope, Figs.~\ref{Fig3}(a)-(b) further define the theoretical bounds for any Daniels system with varying ductility, including Figs.~\ref{Fig3}(c)-(d). That is, under the same component set and applied loads,
    \begin{equation}\label{Eq13}
    (\beta_s)_{\mathrm{series}}\le(\beta_s)_{\mathrm{brittle}}\le(\beta_s)_{\mathrm{general}}\le(\beta_s)_{\mathrm{ductile}}\le(\beta_s)_{\mathrm{parallel}},
    \end{equation}
     where $(\beta_s)_{\mathrm{brittle}}$, $(\beta_s)_{\mathrm{ductile}}$, and $(\beta_s)_{\mathrm{general}}$ denote the Daniels system reliability indices with perfectly brittle, ideally ductile, and general components, respectively. Fig.~\ref{Fig4} visualizes the hierarchical relationship of three-component systems via their conditional failure domains, generalizing Figs.~\ref{Fig1} and \ref{Fig3}.

    \subsubsection{Rotatable Daniels system with asymmetric redistribution and resistance allocation}\label{sec223}
\begin{figure}[htbp]
    \centering
    \includegraphics[width=0.35\textwidth]{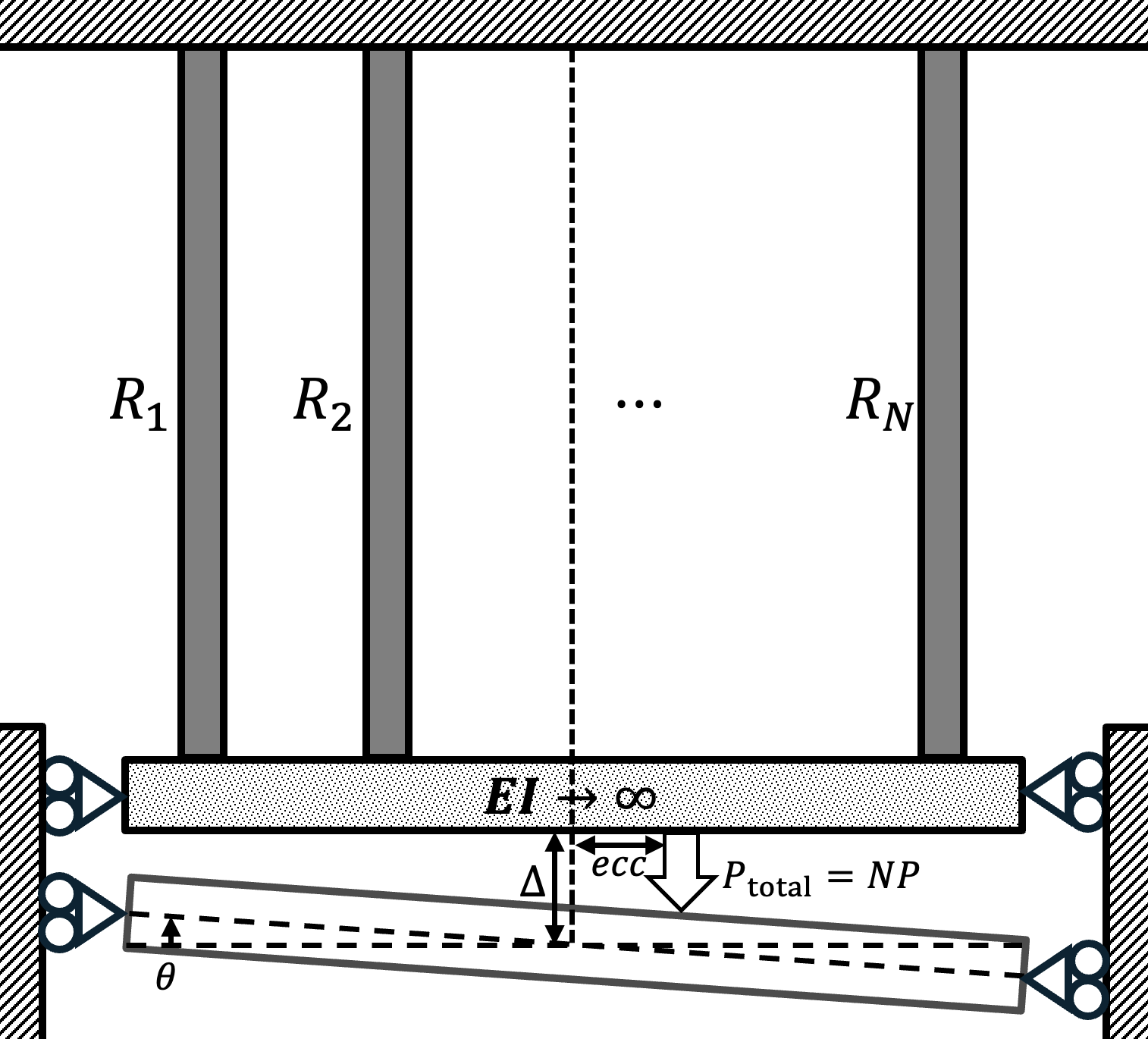}
    \caption{Conceptual illustration of an $N$-component rotatable Daniels system.}
    \label{Fig5}
    \end{figure}

    \noindent While the Daniels system provides foundational insights into load redistribution, it is limited in capturing the asymmetric redistribution induced by deck rotation under eccentric loading. To incorporate the eccentric loading effect, the Daniels system is generalized to a two-degree-of-freedom rotatable Daniels system based on the Courbon theory (i.e., rigid-body motion), as shown in Fig.~\ref{Fig5}. The spacing between components is set to be uniform. Under the assumption, the displacement of component $i$ is expressed as $u_i=\Delta+\theta(x_i-x_c)$, where $\Delta$ is the vertical displacement at the system centroid, $\theta$ is the rotation angle, $x_i$ is the transverse coordinate of component $i$, and $x_c$ is the transverse coordinate of the system centroid. An equal component design (ECD) is adopted first so that each resistance follows the same probability distribution, allowing the variation in system reliability to consider the eccentric load redistribution effect. Then, an ERD is also explored, in which the component resistances are recalibrated based on the initial eccentric load distribution so that $\beta_{c,i}$ is equalized among components with positive initial load shares. Specifically, $\E{R_i}=N\smash{D_i^{(0)}}\E{R}$, where $\smash{D_i^{(0)}}$ is the initial load-share coefficient, preserving the total mean resistance.

    To accurately capture the system resistance under path-dependent asymmetric redistribution, a push-down algorithm is used. The approach traces the physically reachable sequence of yielding, failure, and redistribution events. At the $k$-th load redistribution, the components are partitioned into the elastic set $\smash{E_k}$, yielded set $\smash{Y_k}$, and failed set $\smash{F_k}$. $\smash{Y_k}$ contains components currently undergoing plastic loading, while $\smash{E_k}$ includes previously yielded components undergoing elastic unloading. Elastic components under compression are treated as inactive without resisting force and reactivate when subsequent deformation restores tension. Component $i\in\smash{Y_k}$ carries the plateau resisting force $\smash{F_i}=\smash{R_i}$, while the remaining load and moment are carried by the active elastic components $\smash{E_k^*}\subseteq\smash{E_k}$. Accumulated plastic displacements are retained during elastic unloading. Based on incremental force and moment equilibrium, the load-share coefficient $\smash{D_i}$ assigned to the active elastic component $i\in\smash{E_k^*}$ is derived as
    \begin{equation}\label{Eq14}
    \{D_i\}_{i\in E_k^*}=\frac{1}{N_{E_k^*}}+\frac{e_k^*(x_i - x_{c,E_k^*})}{\sum_{j\in E_k^*}(x_j - x_{c,E_k^*})^2},
    \end{equation}
    where $\smash{N_{E_k^*}}$ is the number of active elastic components, $\smash{x_{c,E_k^*}=\sum_{j\in E_k^*}(x_j/N_{E_k^*})}$ is their centroid, and $\smash{e_k^*=ecc+x_c-x_{c,E_k^*}}$ is the eccentricity of the applied load relative to the centroid. Between state changes, each resisting-force increment satisfies $\smash{dF_i=D_idP_\text{total}}$ for $i\in\smash{E_k^*}$.

    Changes in the active elastic subset may shift its centroid and alter the load distribution. Following each component failure, force and moment equilibrium must be restored at the same external load before loading resumes. The system resistance is defined as the maximum equilibrated load attained during the push-down process. The detailed procedure is presented in \ref{AppenA}.

    \subsection{Probabilistic modeling of load and resistance}\label{sec23}
    \noindent For system reliability analysis (SRA), the probabilistic models of loads $P$ and component resistances $R_i$ are assumed to follow certain distributions. The distribution parameters for each distribution are calibrated to match the prescribed moments ($\E{P}$, $\E{R}$, $\delta[P]$, and $\delta[R]$). While the moments are assigned individually, $P$ and $\{R_i\}$ are assumed to be statistically independent of each other.

    While independent resistances can be characterized directly from the moments, the correlated resistances require a dependence model to define the joint behavior. In this paper, the statistical dependence among $R_i$ is modeled by an equicorrelation coefficient $\rho_R$, i.e., $\corr{R_i,R_j}=\rho_R$ for $i\neq j$. For Gaussian distributions, the jointly correlated variables can be handled directly through linear transformations, while for lognormal distributions they can be treated in an equivalent Gaussian space after log-transformation. To maintain a unified framework for other distributions, a Gaussian copula-based approach is employed using the Nataf transformation \cite{nataf1962determination,der1986structural,liu1986multivariate}.

    By combining the means and CVs with $\rho_R$, the joint probability density function (PDF) of resistances can be fully specified as well as the load. The established joint PDF provides a unified framework for evaluating $\smash{\beta_s}$ across the structural configurations introduced in Section~\ref{sec22}. Based on the formulation, SRA can be carried out using analytical, approximation-based \cite{hohenbichler1982first}, bound-based \cite{song2003bounds,lee2021multi,byun2025branch}, or simulation-based methods \cite{mahadevan2000adaptive}, depending on the system type and the distribution family. The computational strategies for each system-distribution combination, ranging from direct integration to advanced sampling-based estimators, are detailed in Section~\ref{sec24}.

    \subsection{Evaluation of system reliability and redundancy factor}\label{sec24}
    \subsubsection{Forward system reliability analysis}\label{sec241}
    \noindent The SRA is implemented through a structured forward problem that synthesizes the system LSF $g_s$ formulation in Section~\ref{sec22} with the joint probabilistic model in Section~\ref{sec23}. The procedure consists of the following four main steps:

    \begin{enumerate}[leftmargin=1.5em]
    \item Distribution model calibration: For the given $\E{P}$, $\delta[P]$, and $\delta[R]$, $\E{R}$ is determined to satisfy $\smash{\beta_c}=\smash{\bar{\beta}}$. For Gaussian and lognormal distributions, $\E{R}$ is analytically obtained from the closed-form expressions introduced in Eqs.~\eqref{Eq2}--\eqref{Eq3}, respectively. Otherwise, the parameters of the distributions are determined numerically to satisfy the target reliability while retaining the prescribed CVs.

    \item Joint PDF model: The distribution models are integrated with the equicorrelation coefficient $\rho_R$ to construct the joint PDF. For non-Gaussian distributions, the equivalent Gaussian-space correlation $\rho_Z$ is obtained via the Nataf mapping to define the joint PDF.

    \item System LSF characterization: The system LSF $g_s$ for non-redistributive systems is determined by the specific topological configuration, whereas the formulation for Daniels systems is governed by $\mu$ as in Eqs.~\eqref{Eq7}--\eqref{Eq11}.

    \item System reliability evaluation: $\beta_s=-\Phi^{-1}(\Prob{g_s\le0})$ is evaluated by integrating the system failure domain with the calibrated joint PDF.
    \end{enumerate}

    The computational approach is selectively applied based on the interplay between the system topology and the distribution family. For Gaussian distributions, $\smash{\beta_s}$ is evaluated accurately via multivariate normal integration \cite{genz1992numerical} for non-redistributive and ideally ductile Daniels systems. For lognormal distributions, series and parallel systems can be addressed by mapping the problem into an equivalent Gaussian space through log-transformation, while ideally ductile Daniels systems are approximated via the moment-matched approximation \cite{fenton1960sum, cornell1969probability, hasofer1974exact}. \ref{AppenB} derives the exact and approximate solutions for series/parallel systems and ideally ductile systems, respectively, under the lognormal assumption as a representative example. For perfectly brittle Daniels systems, although asymptotic solutions based on a Gaussian approximation were proposed \cite{gollwitzer1990reliability}, they are  inaccurate for small systems due to the slow convergence. For other distributions or for generalized Daniels systems, closed-form reliability expressions are unavailable in general, and simulation-based evaluation is required.

    Herein, conditional importance sampling (CIS) \cite{blackwell1947conditional,xiao2020structural,lee2025dual} is used to evaluate the investigated Daniels models. In CIS, the conditioned system failure probability is analytically evaluated as $\Prob{g_s\le0|\smash{R_\mathrm{sys}^{(i)}}}=1-\smash{F_{P_\mathrm{total}}}(\smash{R_\mathrm{sys}^{(i)}})$ for each sampled $\smash{R_\mathrm{sys}^{(i)}}$. Then, by marginalizing the conditional probability over $\smash{R_\mathrm{sys}^{(i)}}$, one can obtain $\beta_s=-\Phi^{-1}\left(\mathbb{E}_{R_\mathrm{sys}}\left[\Prob{g_s\le0|R_\mathrm{sys}}\right]\right)=\Phi^{-1}\left(\mathbb{E}_{R_\mathrm{sys}}\left[F_{P_\mathrm{total}}\left(R_\mathrm{sys}\right)\right]\right)$. By analytically integrating the distribution of $P_\mathrm{total}$ and weighting $R_\mathrm{sys}$, the variance-reduction sampling method can capture the rare system failure events accurately with a significantly reduced number of samples.
    
    \begin{figure}[htbp]
    \centering
    \includegraphics[width=.7\textwidth]{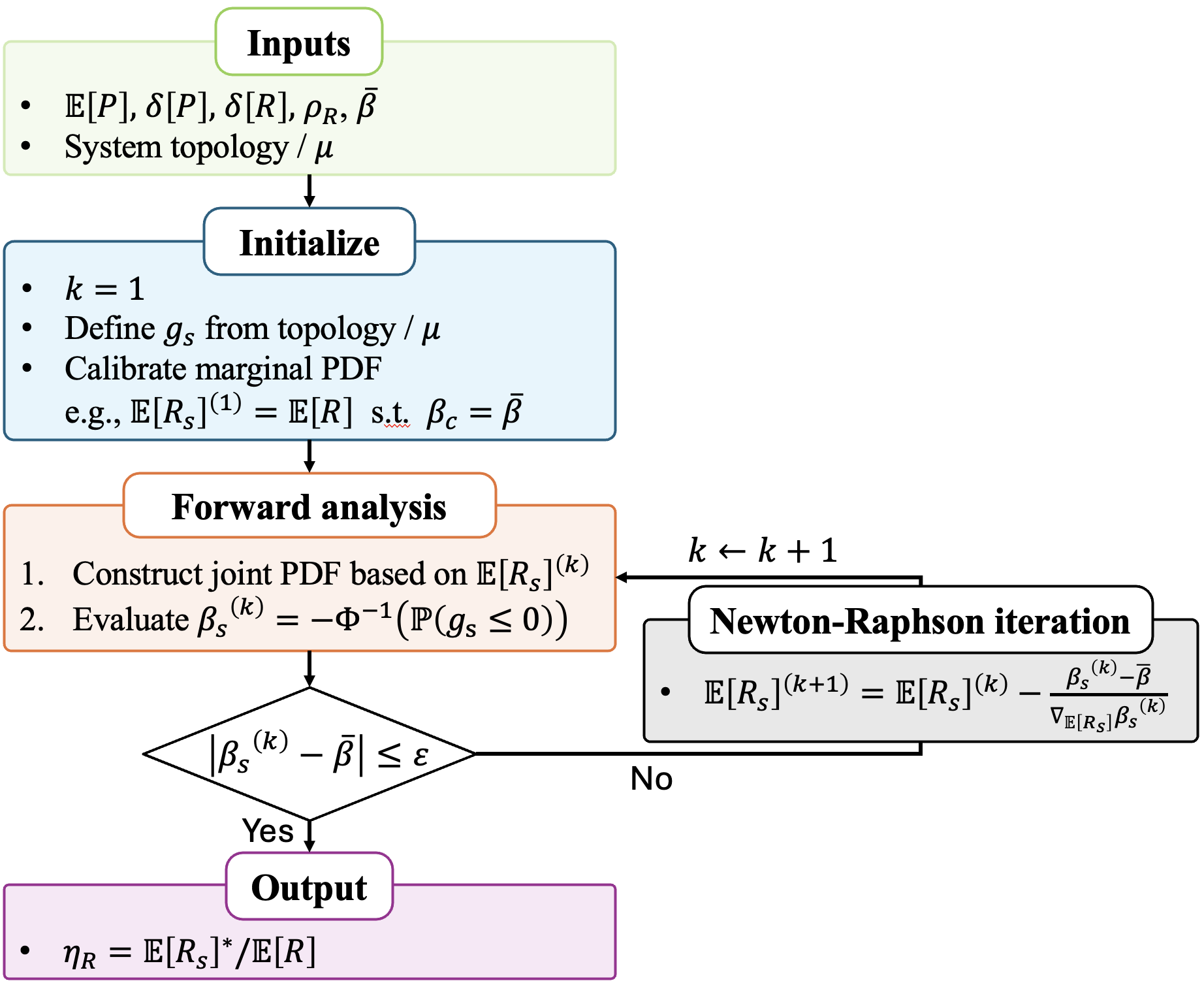}
    \caption{Flowchart of inverse calibration procedure for $\smash{\eta_R}$.}
    \label{Fig6}
    \end{figure}

    \subsubsection{Inverse calibration of the redundancy factor}\label{sec242}
    \noindent The redundancy factor $\smash{\eta_R}$ is quantified through an inverse calibration that updates $\smash{\E{R_s}}$ until the corresponding $\smash{\beta_s}=\smash{\bar{\beta}}$ is satisfied. Fig.~\ref{Fig6} illustrates the procedure of inverse calibration to determine $\smash{\eta_R}$. The calibration is initialized with $\smash{\E{R_s}^{(1)}}=\E{R}$ and the corresponding $\smash{\beta_s^{(1)}}$ evaluated from Section~\ref{sec241}. To minimize the residual $\smash{\beta_s^{(k)}}-\smash{\bar{\beta}}$, $\E{R_s}$ is updated using the Newton-Raphson scheme as
    \begin{equation}\label{Eq15}
    \E{R_s}^{(k+1)}=\E{R_s}^{(k)}-\frac{\beta_s^{(k)}-\bar{\beta}}{\nabla_{\E{R_s}}\beta_s^{(k)}},
    \end{equation}
    where $\smash{\nabla_{\E{R_s}}\beta_s^{(k)}}$ denotes the sensitivity of $\smash{\beta_s^{(k)}}$ with respect to $\E{R_s}$. In each iteration, the joint PDF is recalibrated using $\smash{\E{R_s}^{(k+1)}}$, and is used to update $\smash{\beta_s^{(k+1)}}$ following the procedure in Section~\ref{sec241}. The iteration continues until the gap between $\smash{\beta_s^{(k)}}$ and $\smash{\bar{\beta}}$ falls within a certain tolerance $\varepsilon\ll1$. Once the calibrated value $\smash{\E{R_s}^*}$ is obtained, the redundancy factor is computed as $\smash{\eta_R}=\smash{{\E{R_s}^*}/{\E{R}}}$.

    \section{System reliability and redundancy calibration}\label{sec3}
    \noindent In this section, $\beta_s$ is first evaluated using component resistances calibrated to $\beta_c=\bar{\beta}$. Then, the resistance adjustment required to attain $\beta_s=\bar{\beta}$ is quantified using Eqs.~{Eq04}~\eqref{Eq15}. The comparison starts with non-redistributive systems, and is extended to Daniels systems with equal and eccentric load sharing.

    \subsection{Effects of system topology}\label{sec31}
\begin{figure}[H]
    \centering
    \includegraphics[width=\textwidth]{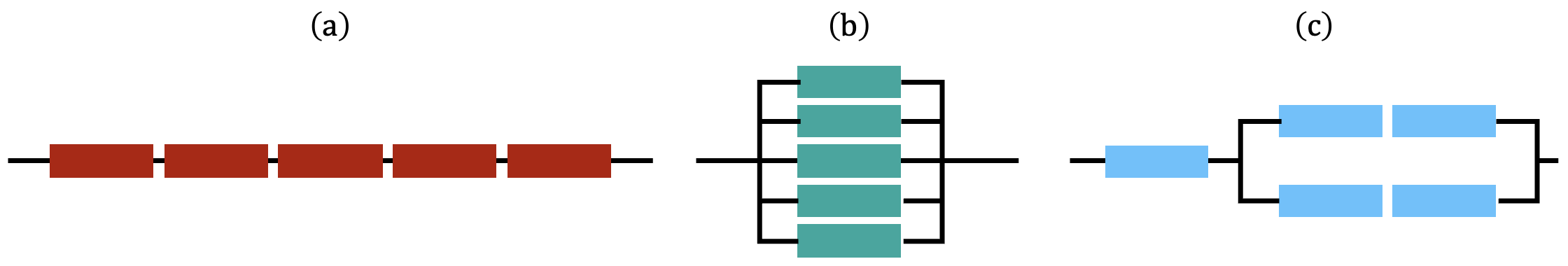}
    \caption{Five-component (a) series, (b) parallel, and (c) mixed systems.}
    \label{Fig7}
    \end{figure}

    \noindent Fig.~\ref{Fig7} visualizes the series, parallel, and mixed systems with five identical components. The values of $\E{P}$, $\delta[P]$, and $\delta[R]$ are assumed to be 1, 0.1, and 0.1, respectively. When both $P$ and $R$ follow Gaussian or lognormal distributions, $\smash{\beta_s}$ can be evaluated through multivariate normal CDF. In contrast, when the load and resistances follow Gumbel and Weibull distributions, respectively, such a closed-form evaluation is no longer available. In this case, $\smash{\beta_s}$ can be approximated using Nataf-based FORM or simulation-based approaches.

\begin{figure}[H]
    \centering
    \begin{subfigure}[b]{\textwidth}
    \centering
    \caption{Evaluation of $\E{R_s}$}
    \includegraphics[width=.8\textwidth]{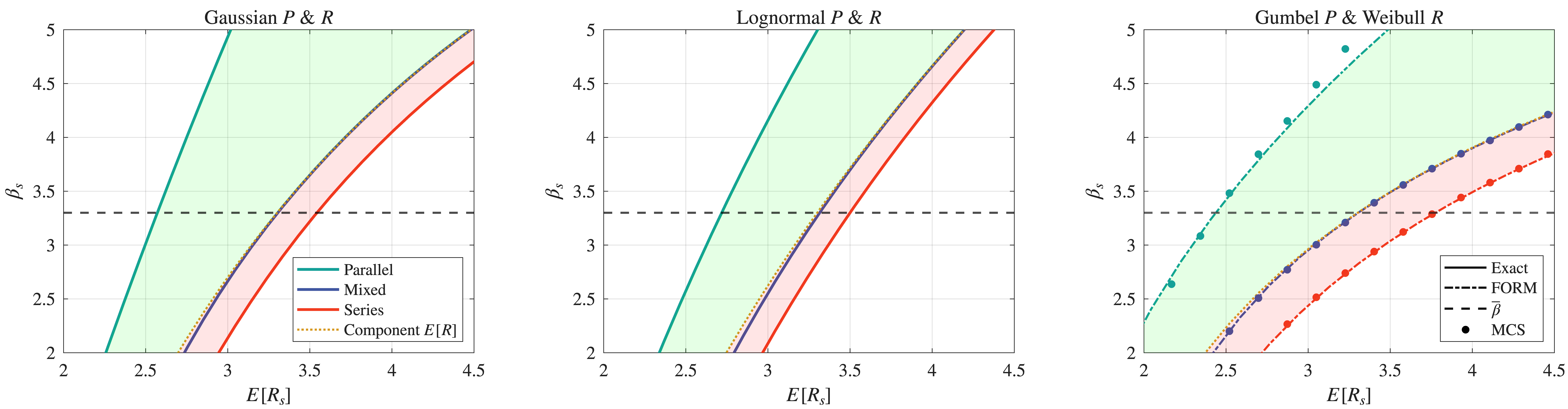}
    \end{subfigure}
    \begin{subfigure}[b]{\textwidth}
    \centering
    \caption{Evaluation of $\smash{\eta_R}$}
    \includegraphics[width=.8\textwidth]{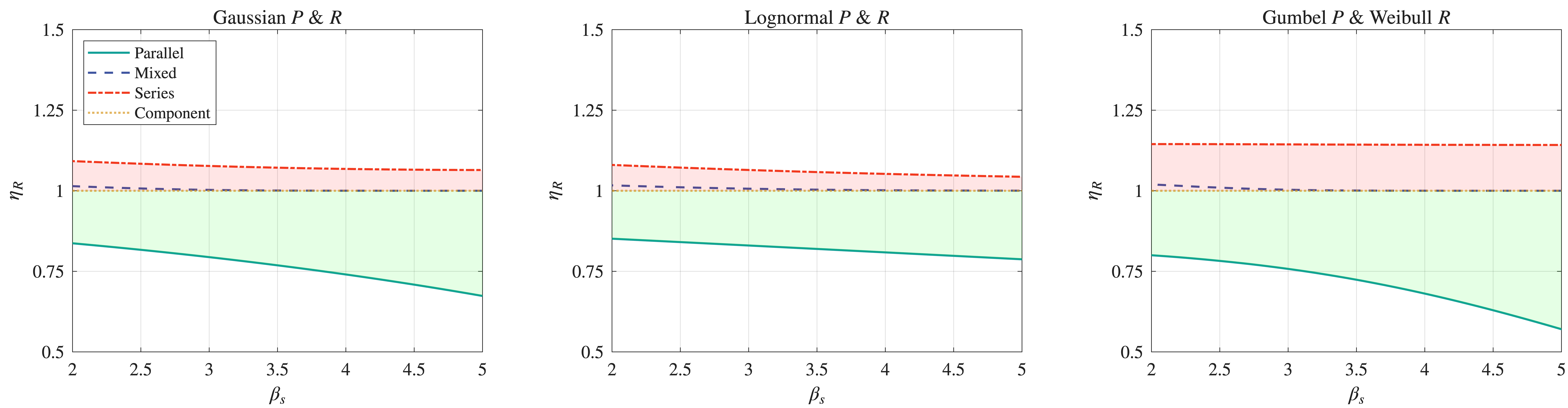}
    \end{subfigure}
    \caption{(a) $\E{R_s}$ and (b) $\smash{\eta_R}$ for varying $\smash{\beta_s}$ with $\rho_R=0$ for five-component systems.}
    \label{Fig8}
    \end{figure}

    Fig.~\ref{Fig8}(a) presents the variation of $\E{R_s}$ as a function of $\smash{\beta_s}$ for various distributional assumptions and system topologies under independent resistances ($\rho_R=0$). In the Gumbel-Weibull combination, approximations using the MCS (points) and the FORM (dotted lines) are presented together. The green ($\smash{\eta_R}<1$) and red ($\smash{\eta_R}>1$) regions, respectively, represent the areas of redundancy benefit and system deficiency, associated with parallel-like and series-like system behaviors. The horizontal dashed line represents the target $\smash{\bar{\beta}}=3.3$ as an example. For each system, the calibrated $\smash{\eta_R}$ is determined by identifying $\E{R_s}$ at the intersection of the reliability curve and the target $\smash{\bar{\beta}}$. The resulting $\smash{\eta_R}$ from the inverse calibration is summarized in Fig.~\ref{Fig8}(b). Across all distributions, the consistent ordering (i.e., $\eta_{R,\text{parallel}}\le\eta_{R,\text{mixed}}\le\eta_{R,\text{series}}$) confirms that topologies are the dominant factor governing $\smash{\eta_R}$, while the distributional assumptions modify the magnitude and tail sensitivity. The mixed system remains close to $\smash{\eta_R}\approx1$ between the other extreme cases. The sensitivity of $\smash{\eta_R}$ with respect to $\smash{\beta_s}$ becomes considerably more pronounced for parallel systems. The distributional effect becomes more pronounced at higher $\smash{\beta_s}$ for parallel systems, where the lower tail of the system resistance is influenced by the extreme-value characteristics of the component distributions.

    As $\rho_R$ increases, the values of $\smash{\eta_R}$ progressively converges to one across different system topologies. Table~\ref{Tab1} summarizes the results for each distribution (or combination), and the tendency is the same. For $\rho_R=0.5$, the differences in $\smash{\eta_R}$ are reduced, showing a gradual homogenization of system behavior as $\rho_R$ increases. In the extreme case of fully correlated resistances ($\rho_R=1$), all systems yield $\smash{\eta_R}=1$ as all components behave identically as a single component.

    \begin{table}[htbp]
    \centering
    \caption{$\smash{\eta_R}$ for five-component systems with $\beta_s=3.3$ under various distributions.}
    \begin{tabular}{c ccc ccc ccc} \toprule & \multicolumn{3}{c}{Gaussian $P$, $R$} & \multicolumn{3}{c}{Lognormal $P$, $R$} & \multicolumn{3}{c}{Gumbel $P$, Weibull $R$} \\ \cmidrule(lr){2-4} \cmidrule(lr){5-7} \cmidrule(lr){8-10} $\rho_R$ & Parallel & Mixed & Series & Parallel & Mixed & Series & Parallel & Mixed & Series \\ \midrule 0.0 & 0.779 & 1.001 & 1.074 & 0.824 & 1.005 & 1.061 & 0.739 & 1.000 & 1.144 \\ 0.5 & 0.853 & 1.009 & 1.069 & 0.889 & 1.010 & 1.054 & 0.777 & 1.001 & 1.136 \\ 1.0 & 1.000 & 1.000 & 1.000 & 1.000 & 1.000 & 1.000 & 1.000 & 1.000 & 1.000 \\ \bottomrule
    \end{tabular}
    \label{Tab1}
    \end{table}

    \subsection{Effects of symmetric redistribution and component ductility}\label{sec32}
    \noindent The analysis of $\smash{\beta_s}$ and $\smash{\eta_R}$ is conducted by systematically varying $\delta[P]$, $\delta[R]$, and $N$, thereby isolating their individual and combined effects on $\smash{\beta_s}$ and $\smash{\eta_R}$ \cite{gollwitzer1990reliability, frangopol2019bridge, teichgraber2023generalized}. Specifically, $\delta[P]=\delta[R]=0.1$, and $N=5$ are set as default values. By varying each parameter independently while fixing others at their defaults, the system reliability sensitivity is identified. The comparison across series, parallel, perfectly brittle, and ideally ductile systems makes it possible to identify the reliability trends between series-like and parallel-like behavior. Since $\E{R}$ is recalibrated to maintain $\smash{\beta_c}=\smash{\bar\beta}$ for each parameter combination, the resulting trends characterize system effects under a common component reliability target.

    Both $P$ and $R_i$ are assumed to follow lognormal distributions. The lognormal assumption not only excludes non-physical negative $P$ and $R_i$, but also facilitates closed-form expressions for distribution parameters, correlation transformation, and the calibration of $\E{R}$ for the target $\smash{\beta_c}=\smash{\bar{\beta}}=3.3$. As discussed in Section~\ref{sec241}, exact reliability expressions are available for the series and parallel systems under lognormal $P$ and $R_i$, while a moment-matched lognormal approximation provides a reference for the ideally ductile Daniels system (see \ref{AppenB}). For the perfectly brittle system, the resistance of each sample is evaluated using Eq.~\eqref{Eq7}. CIS is applied to all system configurations to evaluate $\smash{\beta_s}$ and to determine $\smash{\eta_R}$ through inverse calibration. The results are compared with their corresponding exact or approximate references and $\smash{\beta_c}$.

\begin{figure}[htbp]
    \begin{subfigure}{\textwidth}
    \centering
    \caption{Evaluation of $\smash{\beta_s}$}
    \includegraphics[width=0.75\linewidth]{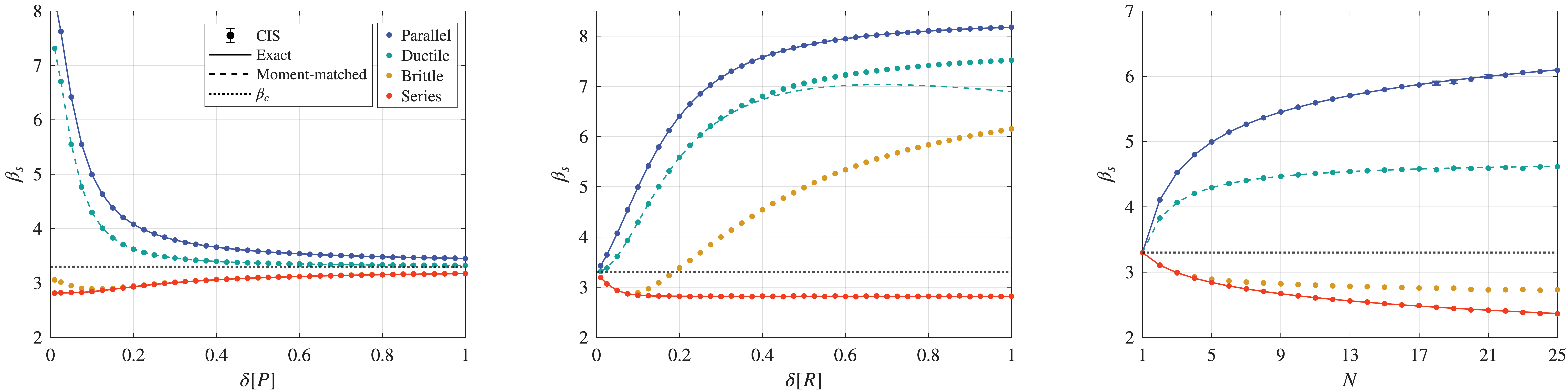}
    \end{subfigure}
    \begin{subfigure}{\textwidth}
    \centering
    \caption{Evaluation of $\smash{\eta_R}$}
    \includegraphics[width=0.75\linewidth]{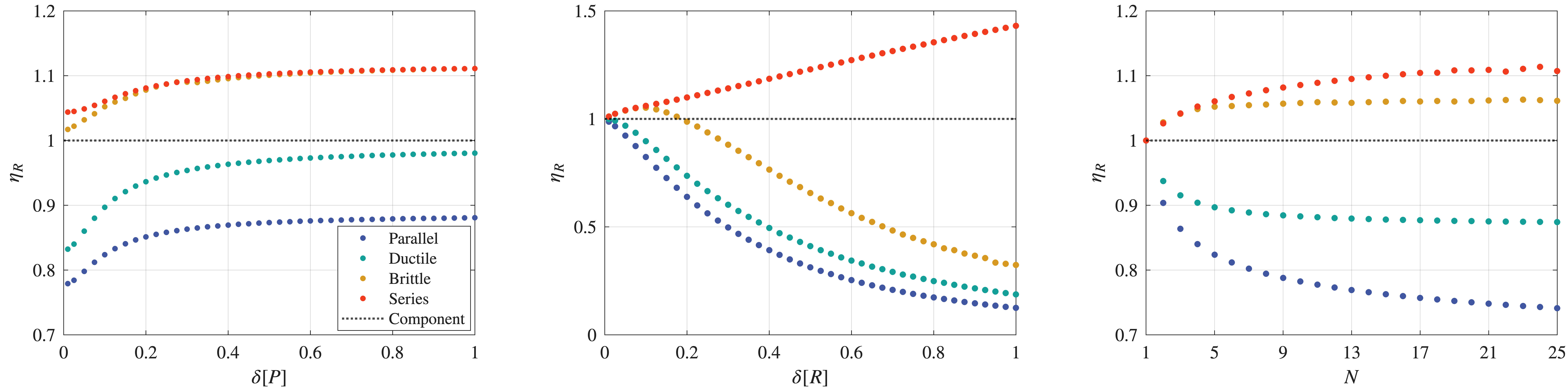}
    \end{subfigure}
    \caption{(a) $\smash{\beta_s}$ and (b) $\smash{\eta_R}$ according to $\delta[P]$, $\delta[R]$, and $N$.}
    \label{Fig9}
    \end{figure}

    Fig.~\ref{Fig9} describes the same system effect from two complementary viewpoints. Depending on changes in $\delta[P]$, $\delta[R]$, and $N$, Fig.~\ref{Fig9}(a) shows the forward analysis results of $\smash{\beta_s}$, whereas Fig.~\ref{Fig9}(b) illustrates the inverse-calibrated $\smash{\eta_R}$ required for $\smash{\beta_s}=\smash{\bar{\beta}}$. In both figures, circle markers and error bars represent the estimates with 95\% confidence intervals (blue: parallel, cyan: ductile, orange: brittle, red: series), while solid and dashed lines visualize the corresponding analytical and moment-matched references, respectively. The approximation fits well for $\delta[R]\le0.3$, whereas discrepancies become more pronounced at larger $\delta[R]$, reflecting differences in higher moments and lower-tail behavior. The horizontal dotted lines ($\smash{\beta_c}=\smash{\bar{\beta}}$, $\smash{\eta_R}=1$) function as a baseline to differentiate parallel-like and series-like system behaviors. Specifically, cases with $\smash{\beta_s}>\smash{\beta_c}$ or $\smash{\eta_R}<1$ identify redundant system performance, and vice versa.

\begin{figure}[htbp]
    \includegraphics[width=0.98\textwidth]{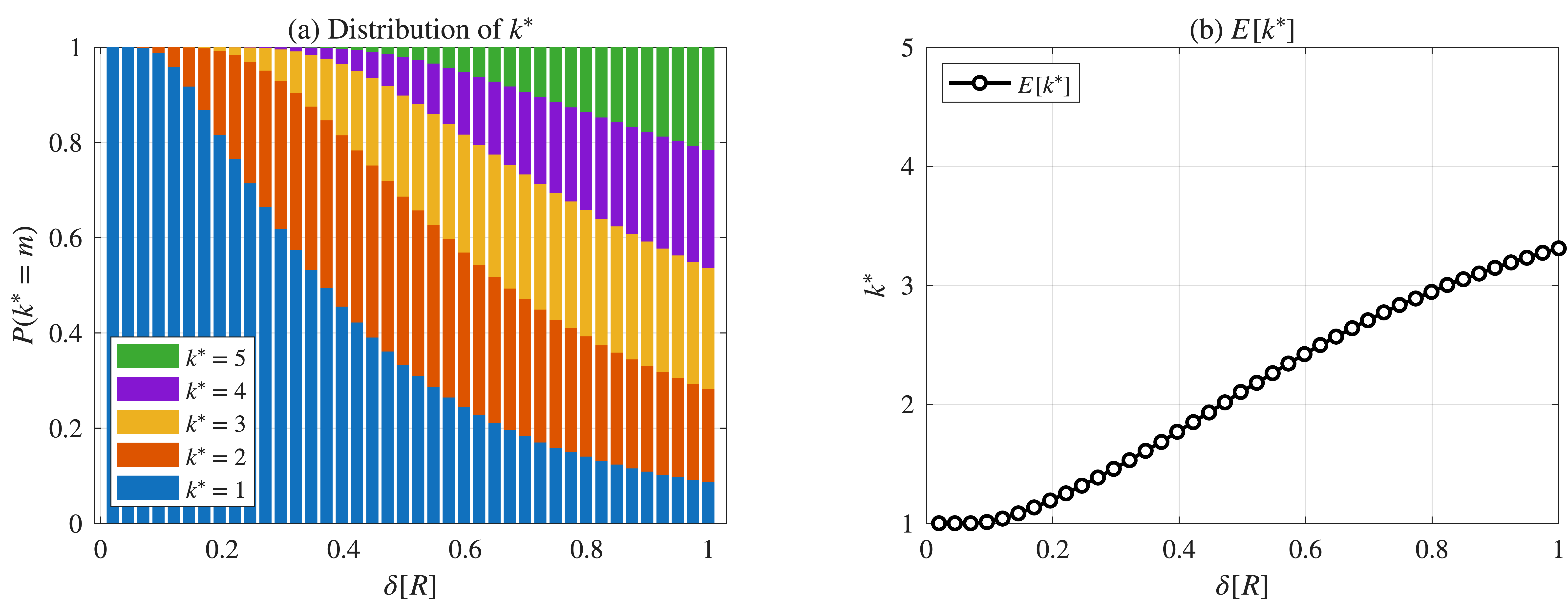}
    \caption{(a) Distribution of $k^*$ and (b) $\E{k^*}$ in the perfectly brittle Daniels system for varying $\delta[R]$.}
    \label{Fig10}
    \end{figure}

    Across all settings, the ordering of system reliability remains consistent with Eq.~\eqref{Eq13}, while that of $\smash{\eta_R}$ is correspondingly inverted. However, it is notable that the sensitivities of $\smash{\beta_s}$ and $\smash{\eta_R}$ are not perfectly symmetric. For example, as $\delta[P]$ increases, the $\smash{\beta_s}$ values of all systems are dominated by $\delta[P]$ and eventually converge to $\smash{\beta_c}$. In contrast, the consistent increase in $\smash{\eta_R}$ with $\delta[P]$ implies a reduced redundancy benefit for parallel-like systems and a greater required resistance adjustment for series-like systems. Regarding $\delta[R]$, the increase provides the reliability benefit of parallel topology and ductile load sharing, while causing a linear increase of $\smash{\eta_R}$ in series systems. Especially, the perfectly brittle system exhibits a counterintuitive non-monotonic response to $\delta[R]$. Although increasing resistance variability initially amplifies the lower tail and reduces $\smash{\beta_s}$, further increase in $\delta[R]$ creates strong upper-order survivors that can sustain redistributed loads, thereby shifting the system from first-failure-dominated series-like behavior to a more parallel-like response. The transition mechanism can be clarified through $k^*$. As shown in Fig.~\ref{Fig10}, $k^*$ explains the ordered-failure stage governing the peak resistance using the order statistics. At small $\delta[R]$, the peak resistance is attained at the first component failure, i.e., $\Prob{k^*=1}\approx1$. As $\delta[R]$ increases, the peak resistance moves to later failure stages, consistent with the recovery toward a more parallel-like response in Fig.~\ref{Fig9}.

\begin{figure}[H]
    \centering
    \begin{subfigure}[b]{0.48\textwidth}
    \caption{$\smash{\beta_s}$ according to $\delta[P]$ and $\delta[R]$}
    \includegraphics[width=\textwidth]{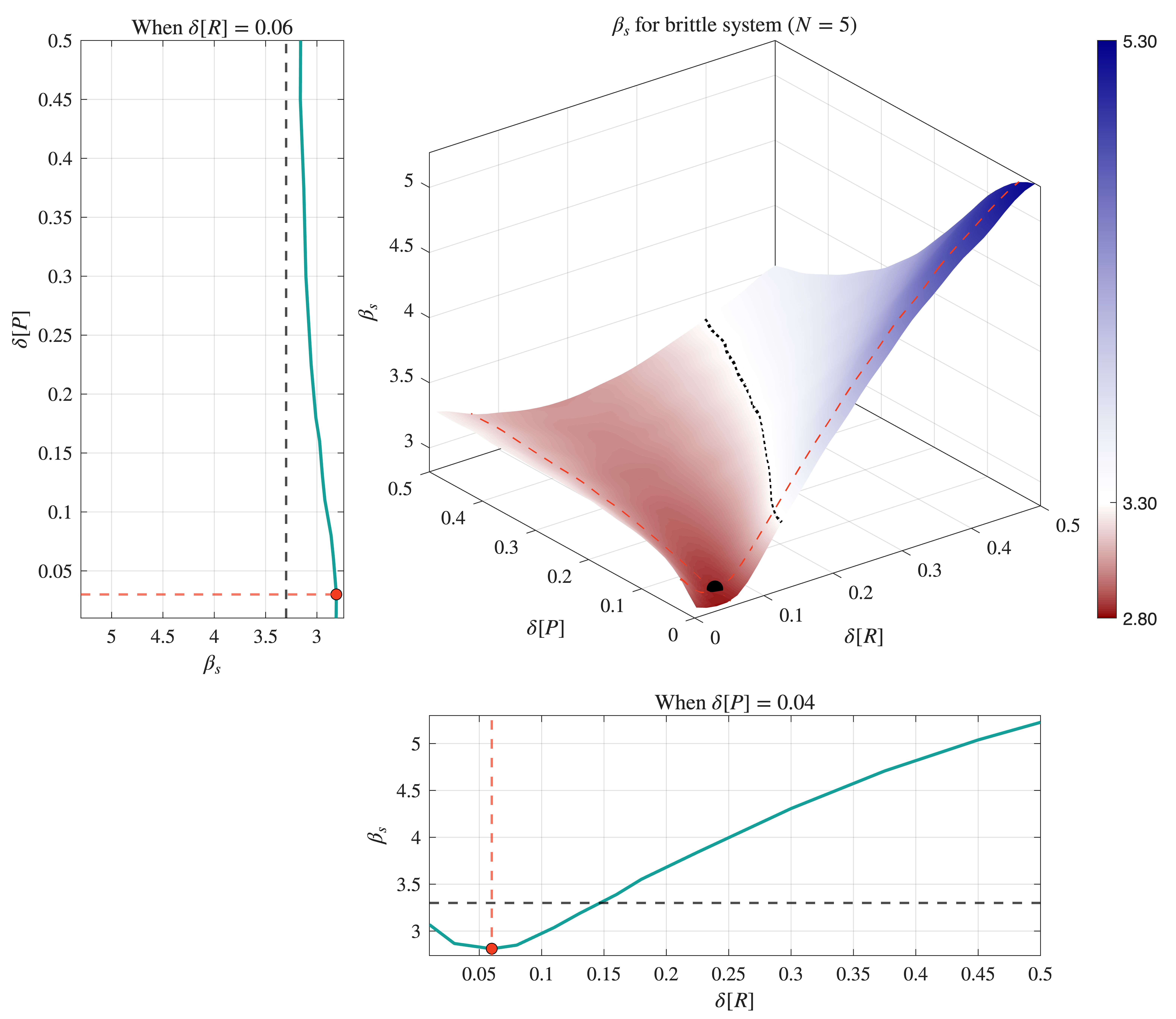}
    \end{subfigure}
    \hfill
    \begin{subfigure}[b]{0.48\textwidth}
    \caption{$\smash{\eta_R}$ according to $\delta[P]$ and $\delta[R]$}
    \includegraphics[width=\textwidth]{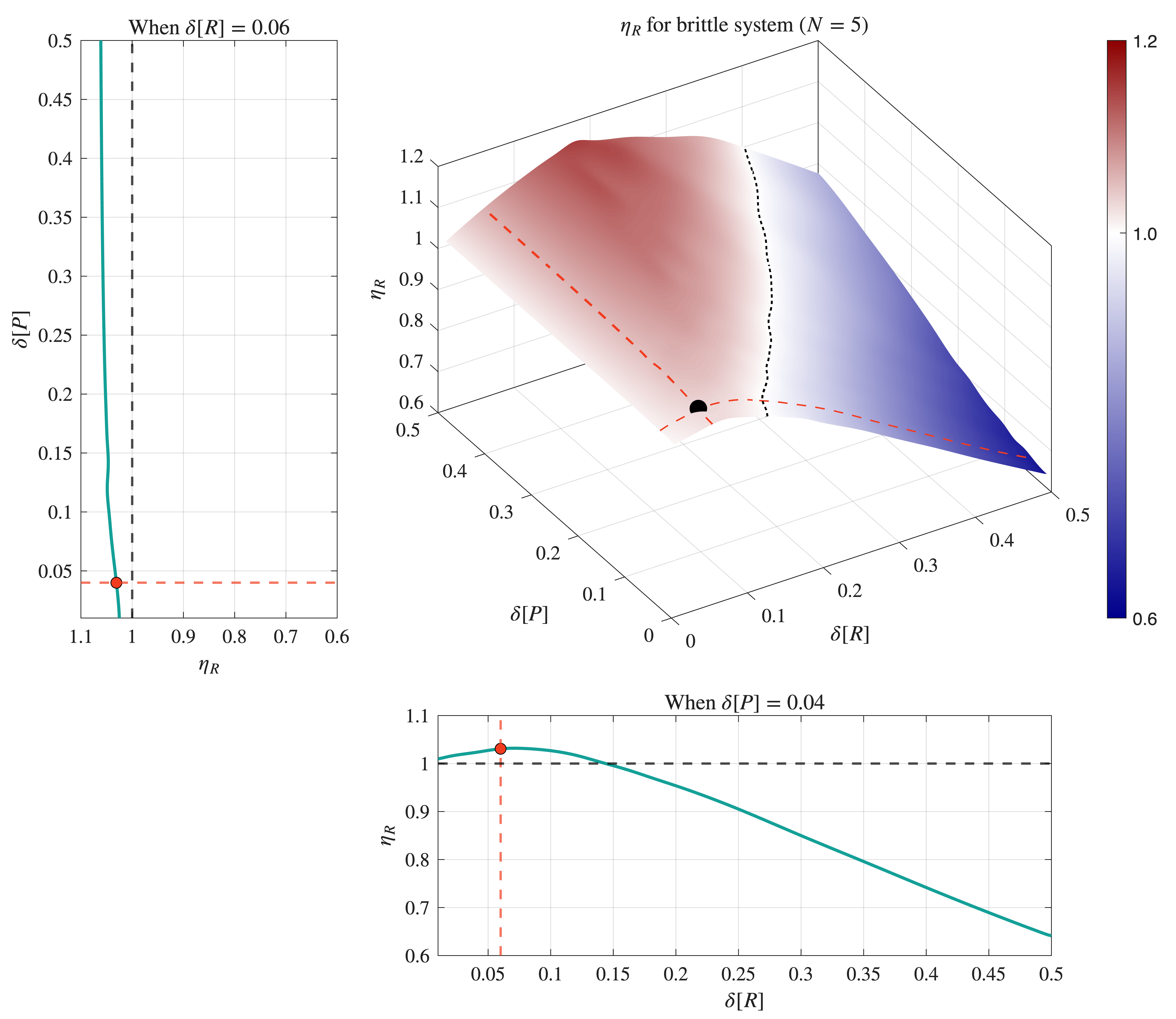}
    \end{subfigure}
    \caption{(a) $\smash{\beta_s}$ and (b) $\smash{\eta_R}$ of perfectly brittle systems as functions of $\delta[P]$ and $\delta[R]$.}
    \label{Fig11}
    \end{figure}

    The behavior of the brittle system is captured in Fig.~\ref{Fig11} by considering the simultaneous changes of $\delta[P]$ and $\delta[R]$. In both figures, blue surfaces represent the system-redundant performance with a high $\smash{\beta_s}$ in forward analysis and a low $\smash{\eta_R}$ in inverse calibration, whereas red surfaces indicate a shift toward series-like behavior. The subplots visualize the cross-section passing through the global minimum of the $\smash{\beta_s}$ surface similar to Fig.~\ref{Fig9}. As mentioned above, the minimum point of $\smash{\beta_s}$ does not coincide with the maximum of $\smash{\eta_R}$. Interestingly, the non-monotonic behavior occurs along the $\delta[R]$ direction, while $\delta[P]$ changes its location and magnitude. For a fixed $\delta[P]$, varying $\delta[R]$ produces a U-shaped valley in $\smash{\beta_s}$ with the corresponding peak in $\smash{\eta_R}$. This counterintuitive trend indicates that $\delta[R]$ plays a dual role in perfectly brittle systems. $\delta[R]$ promotes initial local failures through the lower tail, but it can also restore system redundancy through strong surviving components in the upper tail.
    
    \begin{figure}[H]
    \centering
    \includegraphics[width=0.45\textwidth]{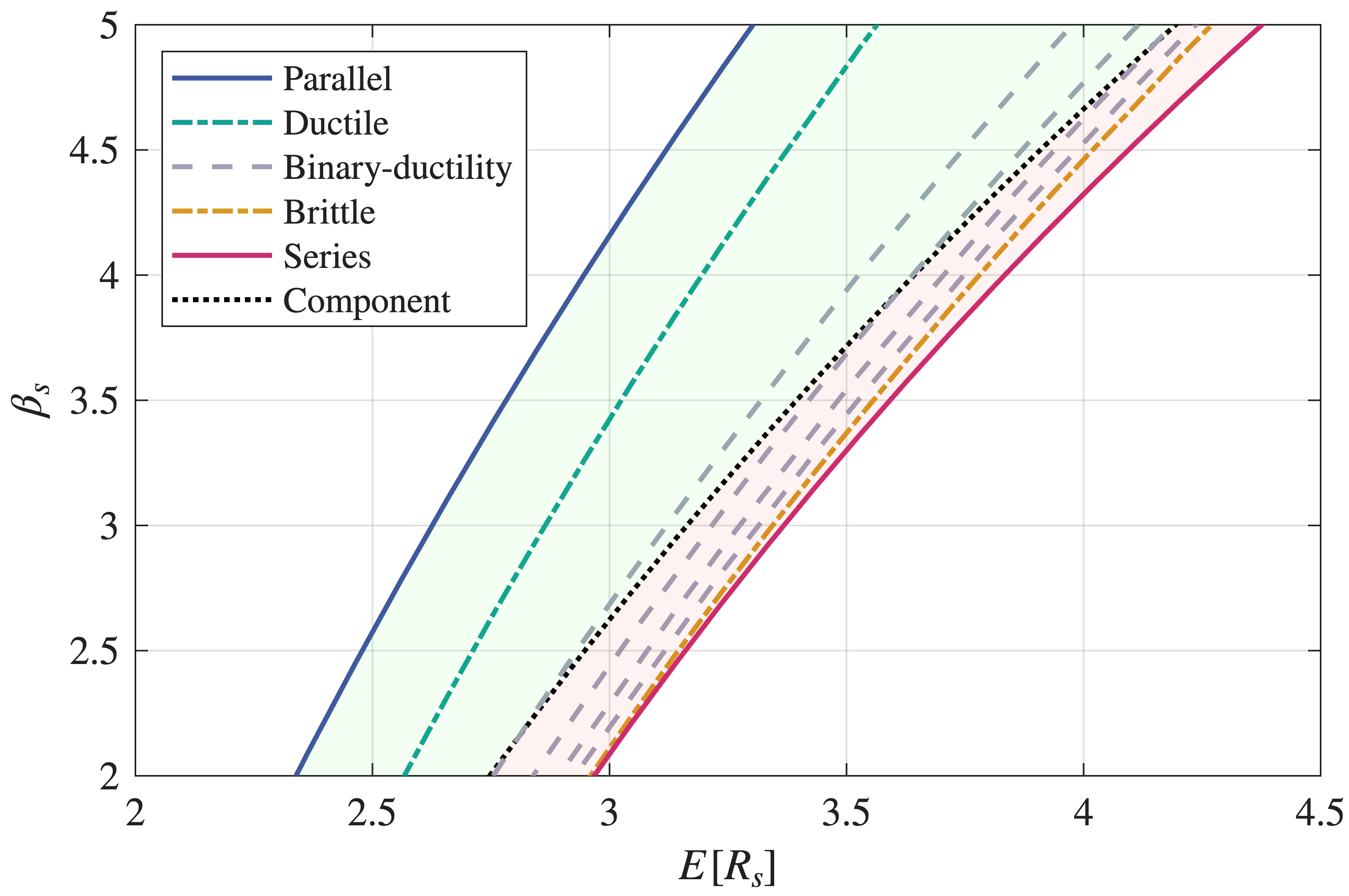}
    \caption{Relationship between $\smash{\beta_s}$ and $\E{R_s}$ in various Daniels systems.}
    \label{Fig12}
    \end{figure}

    Generalizing the ductility spectrum between the perfectly brittle and ideally ductile systems, Fig.~\ref{Fig12} illustrates the behavior of binary-ductility Daniels systems where brittle and ductile components coexist. Most responses remain near the brittle bound, indicating that a few brittle components can significantly restrict the system redundancy. At a fixed $\smash{\beta_s}$, increasing the proportion of ductile components reduces the required $E[R_s]$, with a larger gap between the curves at higher $\smash{\beta_s}$.

    \subsection{Effects of asymmetric redistribution and resistance allocation}\label{sec33}
    \noindent Because of the system symmetry and the identical resistance distribution, only the non-negative eccentricity ($ecc\ge0$) is investigated. To isolate the effects of eccentric load redistribution, the default settings on $\smash{\bar{\beta}}$, $\delta[P]$, $\delta[R]$, and $N$ in Section~\ref{sec32} are reused. The resulting variations in $\smash{\beta_s}$ and $\smash{\eta_R}$ can be regarded as the effects of $\mu$ and the normalized eccentricity $ecc/s_c$, where $s_c$ is the uniform spacing between two adjacent components.

\begin{figure}[htbp]
    \centering
    \includegraphics[width=.8\linewidth]{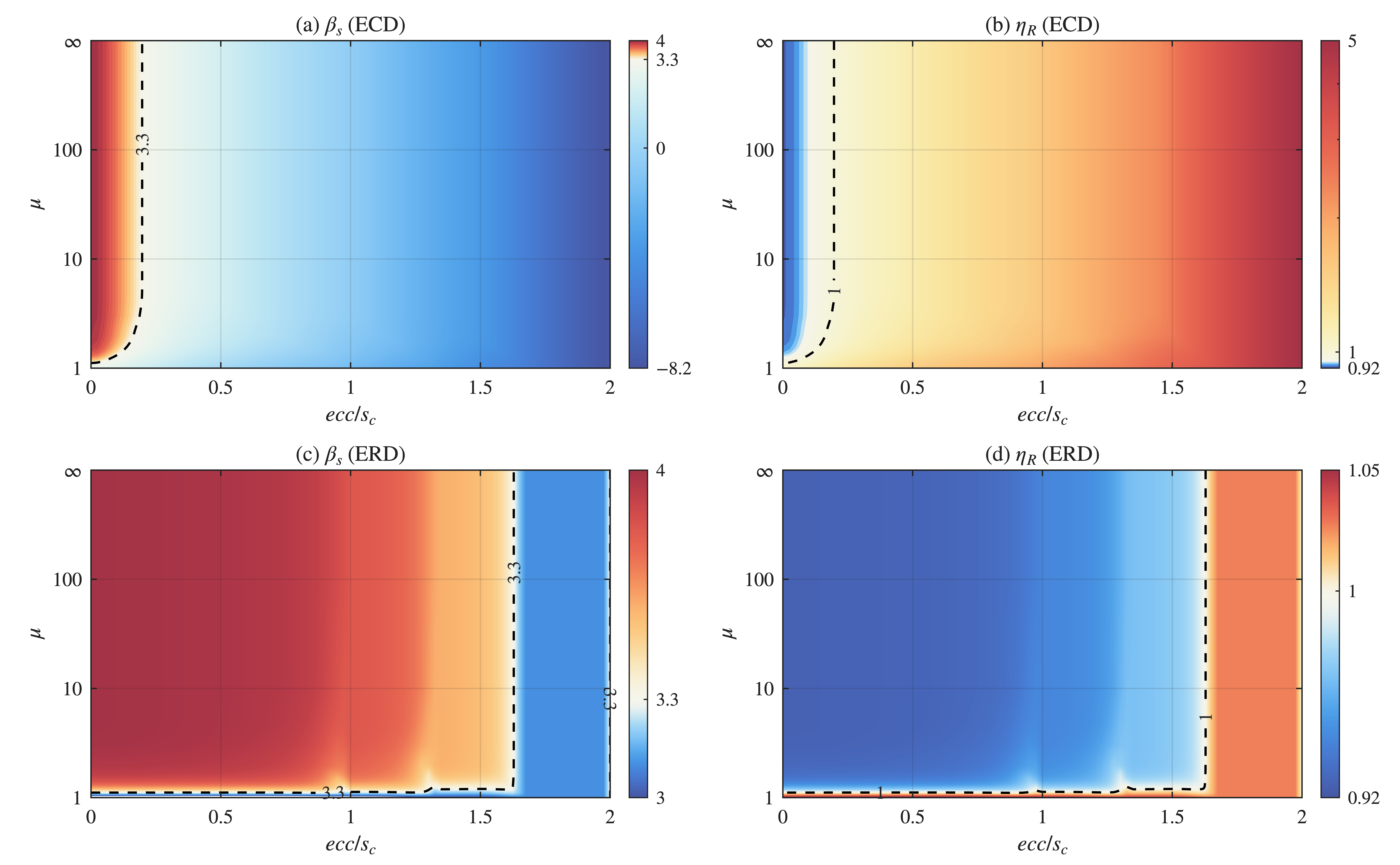}
    \caption{Comparison of $\smash{\beta_s}$ and $\smash{\eta_R}$ for rotatable Daniels systems under ECD and ERD as functions of $ecc/s_c$ and $\mu$.}
    \label{Fig13}
    \end{figure}

    Fig.~\ref{Fig13}(a) illustrates $\smash{\beta_s}$ for the ECD rotatable Daniels system across various combinations of $\mu$ and $ecc/s_c$. The dashed contour line indicates $\beta_s=\beta_c=3.3$. At centered loading ($ecc=0$), ECD and ERD have identical resistance allocations and therefore yield the same $\smash{\beta_s}$ and $\smash{\eta_R}$. However, it is notable that even under centered loading, the rotatable system is not strictly equivalent to the original Daniels system in Section~\ref{sec32}, since the symmetry is broken after local failures and the response must satisfy moment equilibrium in each realization. For perfect brittleness ($\mu=1$), local failures can cause rotation and asymmetric load redistribution, resulting in a lower $\smash{\beta_s}$, i.e., $\smash{\beta_s^\text{rotatable}}=2.857<\smash{\beta_s^\text{original}}=2.889$. For ideal ductility ($\mu\to\infty$), although continued load carrying after yielding increases system resistance relative to the brittle case, moment equilibrium can prevent full utilization of the component resistances, i.e., $\smash{\beta_s^\text{rotatable}}=3.993<\smash{\beta_s^\text{original}}=4.295$.

    Fig.~\ref{Fig13}(b) shows the consistent trends with respect to $\smash{\eta_R}$, which decreases with increasing ductility and increases with eccentricity. In both limiting cases under ECD, $\smash{\beta_s}$ decreases as $ecc$ increases. Increasing ductility expands the eccentricity range satisfying the target reliability. Even the ideally ductile ECD system falls below the target reliability at $ecc/s_c\geq0.2$ under the investigated settings. For finite $\mu$, the response lies between these limiting cases and shows little further variation when $\mu\ge5$.

    The effects of ERD are evident by comparing Figs.~\ref{Fig13}(a)--(b) and (c)--(d). ERD redistributes the same total mean resistance to equalize $\beta_{c,i}$ among the initially loaded components, mitigating the reliability reduction under ECD. In the perfectly brittle case, $\smash{\beta_s}$ remains below $\smash{\beta_c}$. An increase in $\mu$ raises $\smash{\beta_s}$ and reduces $\smash{\eta_R}$. Further increases have little effect beyond a certain level, and $ecc$ mainly governs the response. For the five-component system, the initial active set is changed at $ecc/s_c=1$, $4/3$, and $5/3$, modifying the dependence of reliability on eccentricity. At these points, components on the side opposite to the load become sequentially inactive, producing abrupt changes in the response curves. When $5/3\le ecc/s_c<2$, for example, only two components have positive allocated resistance, and their forces are uniquely determined by force and moment equilibrium. At $ecc/s_c=2$, only the outermost component is required to support the entire load and receives the total mean resistance allocation. The system therefore attains $\beta_s=\beta_c=3.3$ and $\smash{\eta_R}=1$ with a discontinuous change at the endpoint.

    \section{Partial collapse dynamics beyond system reliability}\label{sec4}
    \noindent Inverse calibration in Section~\ref{sec3} addresses the terminal system failure probability, defined for the Daniels systems as the loss of static equilibrium. However, systems calibrated to the same target reliability may differ in how local failures propagate and how much damage accumulates before equilibrium is lost \cite{starossek2011approaches}. Therefore, this section sequentially discusses (1) the size distribution of partial collapse, and (2) the load-conditioned damage accumulation process under stochastic loading.

\begin{figure}[htbp]
    \centering
    \includegraphics[width=.93\linewidth]{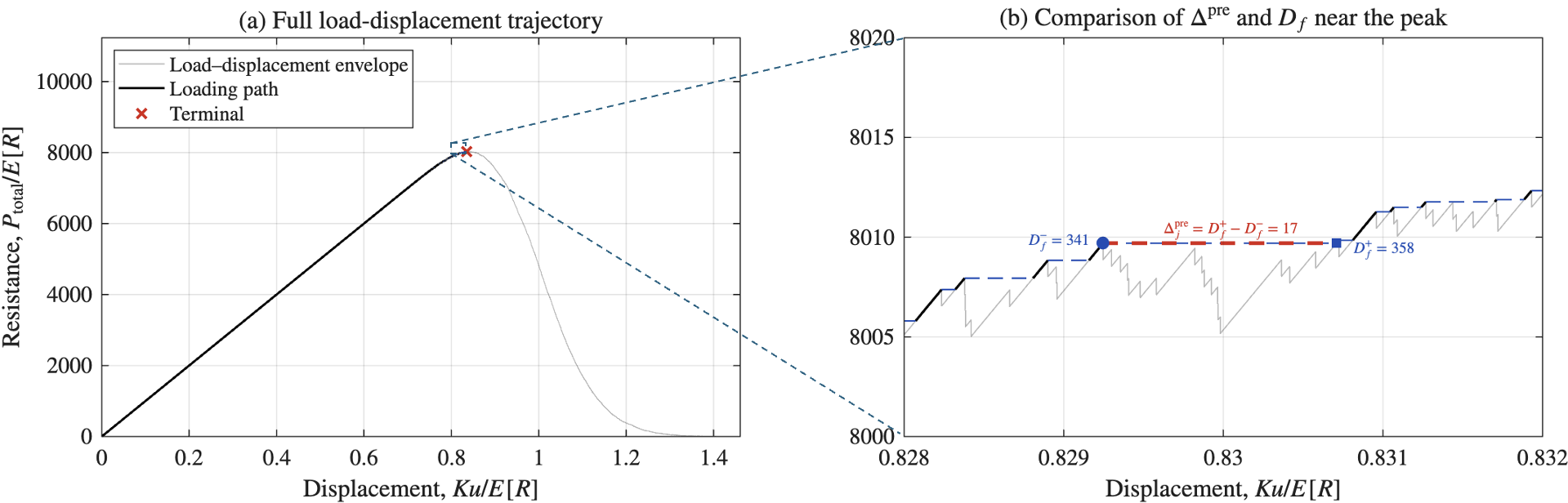}
    \caption{Load-displacement trajectory of Daniels system with 10,000 perfectly brittle components along with $\Delta^\mathrm{pre}$ and $D_f$.}
    \label{Fig14}
    \end{figure}

    To quantify the cascading behavior, the cascade size ($\Delta^\mathrm{pre}$) and the cumulative damage ($D_f$) at a given load are distinguished. Consistent with fiber-bundle models \cite{hansen1994burst,hemmer2007failure,pradhan2010failure}, $\Delta^\mathrm{pre}$ counts the component failures occurring within a single cascade after which the system recovers equilibrium. A cascade is classified as terminal if an admissible equilibrium cannot be recovered at the current external load, and is excluded from the non-terminal cascade statistics. Resistance-controlled cascade analysis is a mechanistic investigation of the redistribution path, and characterizes how local failures propagate before terminal instability, but it is not a system failure probability. In contrast, $D_f$ denotes the cumulative number of failed components. The load-conditioned damage analysis reintroduces the stochastic load model and evaluates the probability of exceeding intermediate damage states. Even for the same $D_f$, the distribution of $\Delta^\mathrm{pre}$ can identify different system cascading dynamics. As a result, $\Delta^\mathrm{pre}$ describes the cascade mechanism, while $D_f$ connects the calibrated reliability to partial-damage probabilities. Fig.~\ref{Fig14} illustrates the difference using a load-displacement trajectory of large-scale Daniels systems with $N=10,000$ perfectly brittle components. Fig.~\ref{Fig14}(a) shows the macroscopic trajectory, while Fig.~\ref{Fig14}(b) concentrates on the microscopic sequence of a non-terminal cascade with $\Delta^{\mathrm{pre}}=D_f^+-D_f^-$. Herein, $D_f^-$ and $D_f^+$ represent the cumulative failures before cascade initiation and after equilibrium recovery, respectively.

    \subsection{Resistance-controlled partial collapse cascading}\label{sec41}
    \noindent The analysis is resistance-controlled, so that the load is monotonically increased to reveal the cascade structure associated with the resistance by measuring the size of $\Delta^\mathrm{pre}$. The load is increased to the next event and held constant until redistribution ceases and an admissible equilibrium is recovered. It is notable that the process does not include the stochastic load distributions. Therefore, the resulting cascade statistics describe the propagation mechanism along the monotonic loading path, but they cannot be directly linked to $\smash{\beta_s}$.

\begin{figure}[htbp]
    \centering
    \begin{subfigure}[b]{0.49\textwidth}
    \includegraphics[width=\textwidth]{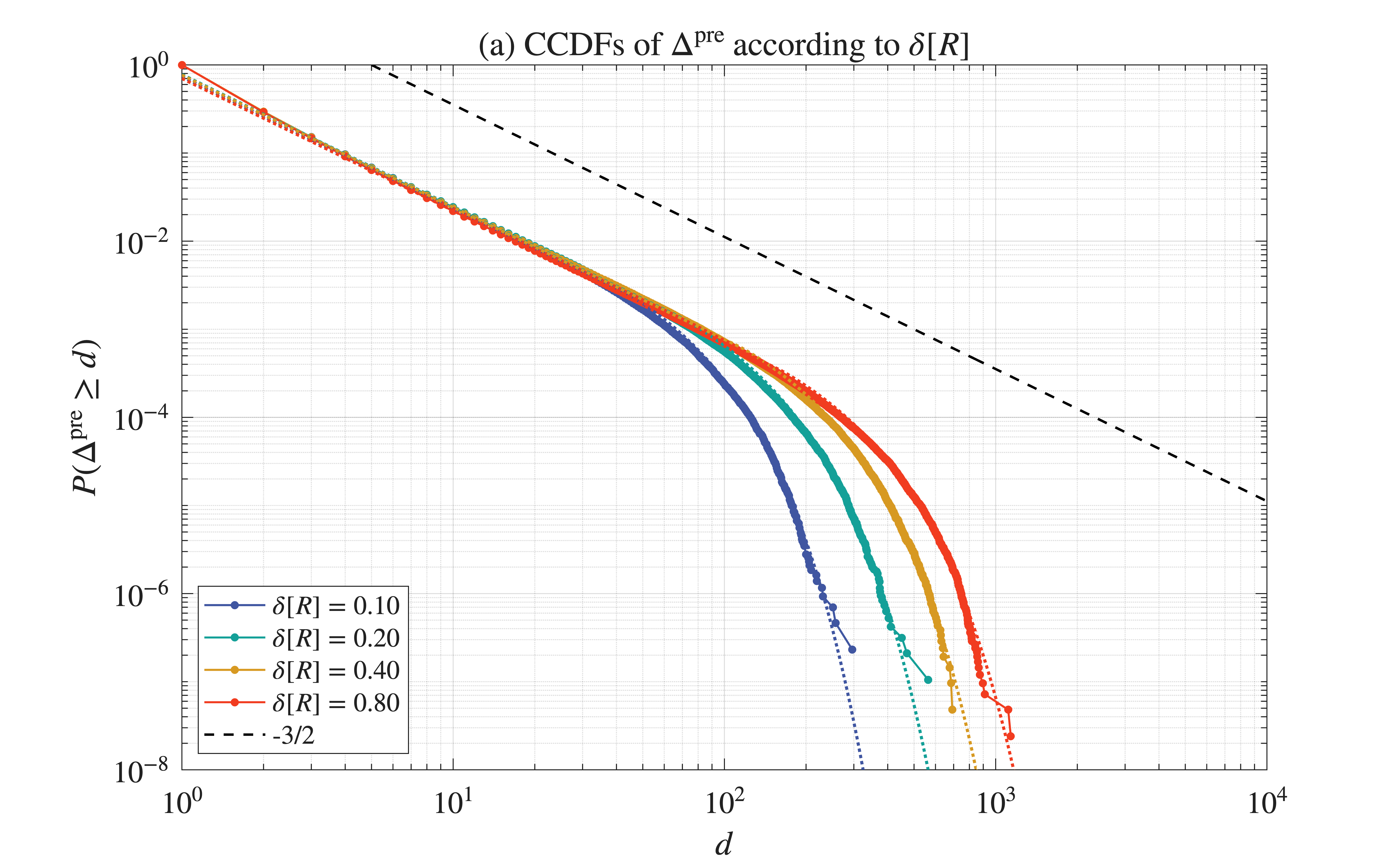}
    \end{subfigure}
    \hfill
    \begin{subfigure}[b]{0.49\textwidth}
    \includegraphics[width=\textwidth]{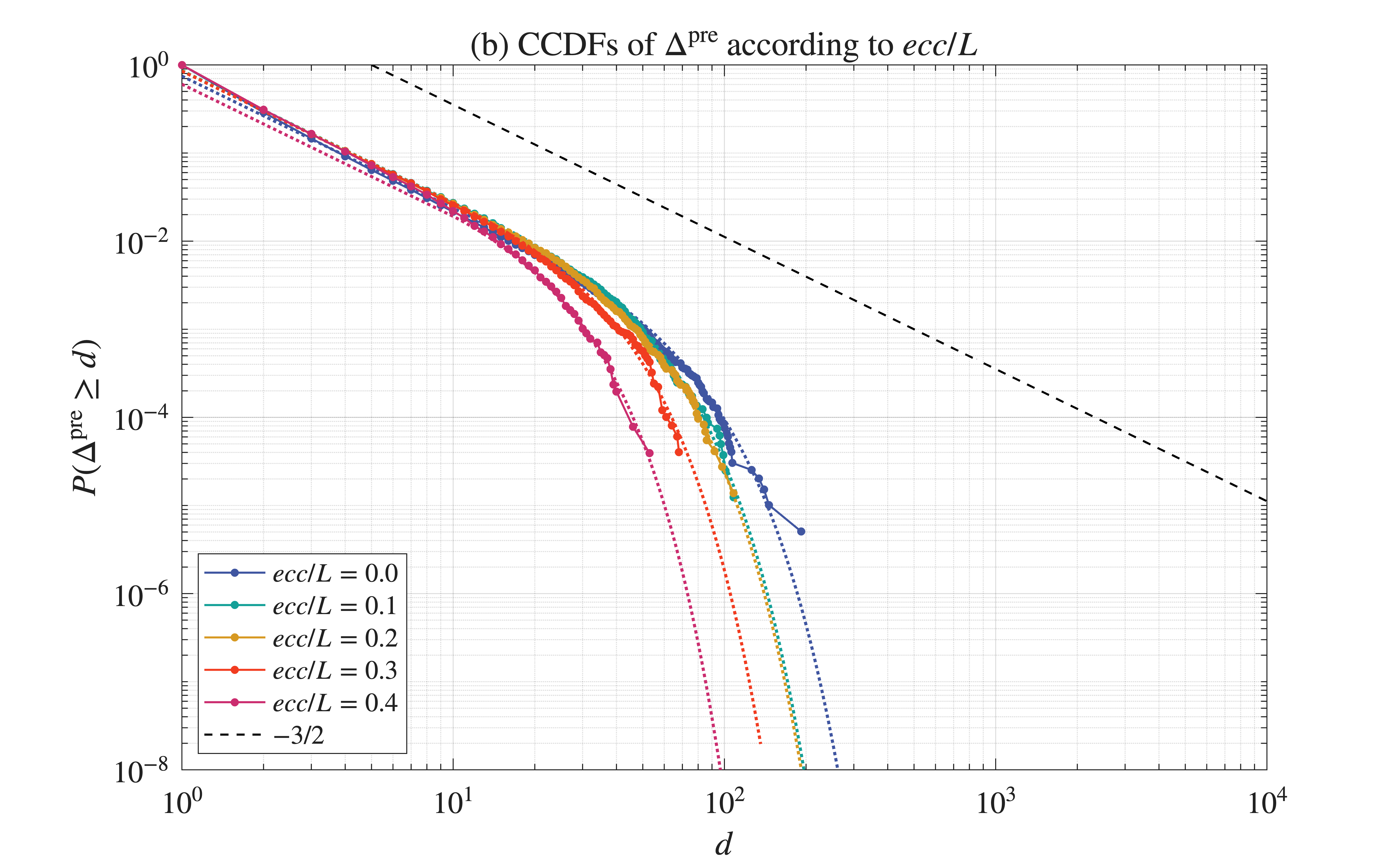}
    \end{subfigure}
    \caption{CCDFs of $\Delta^\mathrm{pre}$ according to (a) $\delta[R]$ in the original Daniels system and (b) normalized eccentricity $ecc/L$ in the rotatable Daniels system with perfectly brittle components.}
    \label{Fig15}
    \end{figure}

    The system behaviors with $10,000$ perfectly brittle components are first examined in Fig.~\ref{Fig15}. Fig.~\ref{Fig15}(a) illustrates the complementary cumulative distribution functions (CCDFs) of $\Delta^\mathrm{pre}$ in the original Daniels system. The empirical CCDFs are approximately parallel to the dashed line ($d^{-3/2}$) before the cutoff range, consistent with the integrated burst-size distribution of brittle equal-load-sharing fiber-bundle models \cite{hemmer1992distribution, hansen1994burst, kloster1997burst} (see \ref{AppenC} for details). For larger $\Delta^\mathrm{pre}$, however, cutoffs (dotted lines) emerge because of the finite partial collapse cascades before losing equilibrium. With increasing $\delta[R]$, the cutoff shifts toward larger $\Delta^\mathrm{pre}$. The tendency is caused by the change of resistance distributions that govern the path-dependent failure sequence. A wider resistance distribution leaves stronger upper tails in the later stages of the redistribution trajectory, thereby allowing the system to sustain larger partial collapse cascades. Thus, larger $\delta[R]$ broadens the observed range of non-terminal cascade sizes. In contrast, Fig.~\ref{Fig15}(b) shows the corresponding CCDFs of $\Delta^\mathrm{pre}$ for the rotatable Daniels system under eccentric loading. For the large-scale cascade analysis, eccentricity is normalized by the total system span $L=(N-1)s_c$. Although the CCDFs of small cascades are similar to each other, upper tails shift toward the left as eccentricity increases, with the clearest separation at $ecc/L=0.3$ and 0.4. At $ecc/L=0.5$, since only the outermost component carries the load, the first failure is terminal and no non-terminal cascade CCDF is defined. Therefore, under the ECD setting, the cutoff behavior of $\Delta^\mathrm{pre}$ is governed by $\delta[R]$ and $ecc$.

    \begin{figure}[htbp]
    \centering
    \begin{subfigure}[b]{1.0\textwidth}
    \caption{CCDFs of $\Delta_f^\mathrm{pre}$}
    \includegraphics[width=\textwidth]{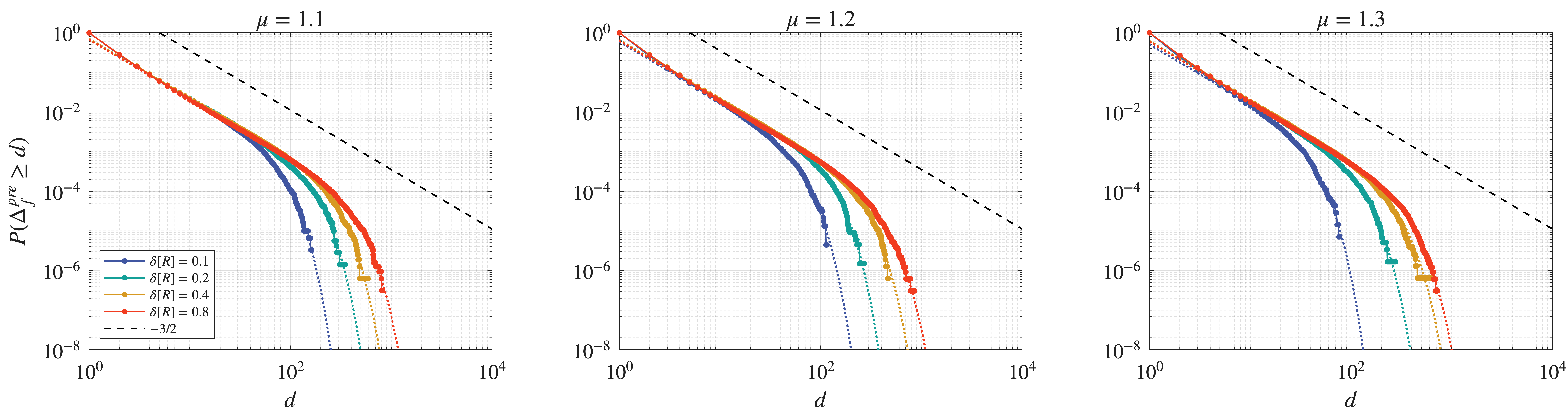}
    \end{subfigure}
    \hfill
    \begin{subfigure}[b]{1.0\textwidth}
    \caption{CCDFs of $\Delta_y^\mathrm{pre}$}
    \includegraphics[width=\textwidth]{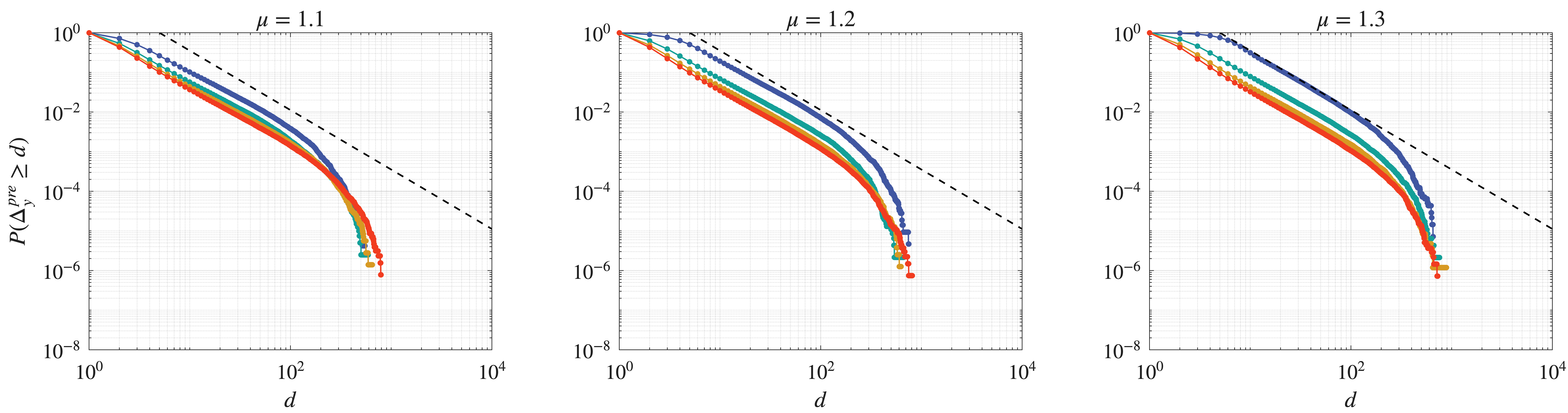}
    \end{subfigure}
    \caption{CCDFs of (a) $\Delta_f^\mathrm{pre}$ and (b) $\Delta_y^\mathrm{pre}$ in finite-ductility Daniels system under various $\mu$ and $\delta[R]$.}
    \label{Fig16}
    \end{figure}

    For finite-ductility systems, $\Delta_f^{\mathrm{pre}}$ and $\Delta_y^{\mathrm{pre}}$ count ultimate failures and yielding events within each non-terminal cascade, respectively. The CCDFs of $\Delta_f^\mathrm{pre}$ in Fig.~\ref{Fig16} show that the ultimate-drop cascade retains the power-law-like regime followed by a finite cutoff as in Fig.~\ref{Fig15}(a). The brittle equal-load-sharing behavior is qualitatively consistent with the mean-field reference in \ref{AppenC}. At a fixed $\mu$, the tendency for the cutoff to shift toward a larger $\Delta_f^\mathrm{pre}$ as $\delta[R]$ increases is also consistent with the brittle case. In contrast, the increase in $\mu$ suppresses large ultimate-drop cascades and shifts the cutoff toward smaller $\Delta_f^\mathrm{pre}$. This occurs because yielded components maintain the plateau resistance over a wider range, so redistribution activity is partially absorbed before abrupt ultimate-drop failures \cite{raischel2006failure}. Meanwhile, the yielding activity shows a different trend. The CCDFs of $\Delta_y^\mathrm{pre}$ increase together with $\mu$, since larger ductility allows more components to yield before ultimate collapse. Ductility partially transfers cascading redistribution from the failure level to the yielding level, as a precursor cascade. The slope partially approaches the $-3/2$ scaling in the brittle cascade, as $\Delta_y^\mathrm{pre}$ represents the transition preceding ultimate drops.

    In terms of yielding activity, smaller $\delta[R]$ tends to produce larger collective yielding unlike $\Delta_f^\mathrm{pre}$. If $\delta[R]$ is large, the yielding events are more widely distributed along the loading path. It shows that finite ductility fundamentally changes the partial collapse process \cite{hidalgo2009avalanche}. While redistribution cascades consist of component failures in the brittle system, those in the finite-ductility system may include both yielding events and ultimate failures. Among cascades containing yielding events, larger values of $\mu$ increases the yielding activity over the intermediate range in Fig.~\ref{Fig16}(b).

    \subsection{Load-conditioned cumulative damage}\label{sec42}
    \noindent For each resistance realization, the minimum total load at which $D_f$ reaches or exceeds $d$ is first determined along the cascade propagation mechanism. The exceedance probability under stochastic loading is then evaluated via CIS as
    \begin{equation}\label{Eq16}
    \Prob{D_f\ge d}=\mathbb{E}_{\mathbf{R}}\left[\Prob{D_f\ge d|\mathbf{R}}\right].
    \end{equation}
    With global collapse assigned to the terminal damage state $D_f=N$, $\Prob{D_f\ge N}=\Prob{P_\mathrm{total}\ge R_\mathrm{sys}}=\Phi(-\beta_s)$ is fixed to the target failure probability via inverse calibration. However, the calibration focuses only on the probability of global collapse, not the intermediate damage probabilities governed by the redistribution mechanism and ductility. Therefore, for $d<N$, $\Prob{D_f\ge d}$ includes both partial-damage states and system failures. The excess above the target system failure probability corresponds to the contribution of partial-damage states.

\begin{figure}[htbp]
    \centering
    \begin{subfigure}[b]{0.48\textwidth}
    \includegraphics[width=\textwidth]{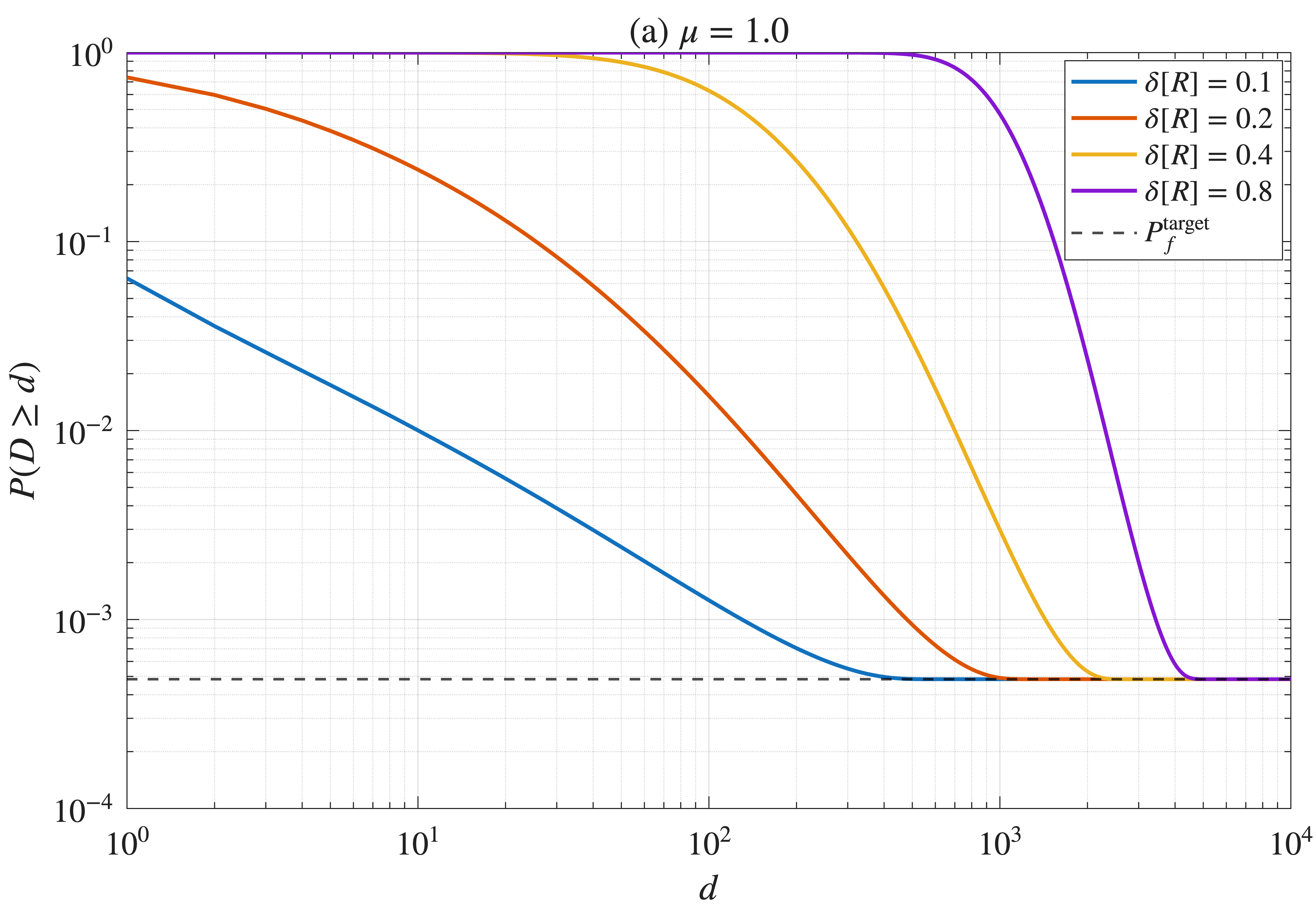}
    \end{subfigure}
    \hfill
    \begin{subfigure}[b]{0.48\textwidth}
    \includegraphics[width=\textwidth]{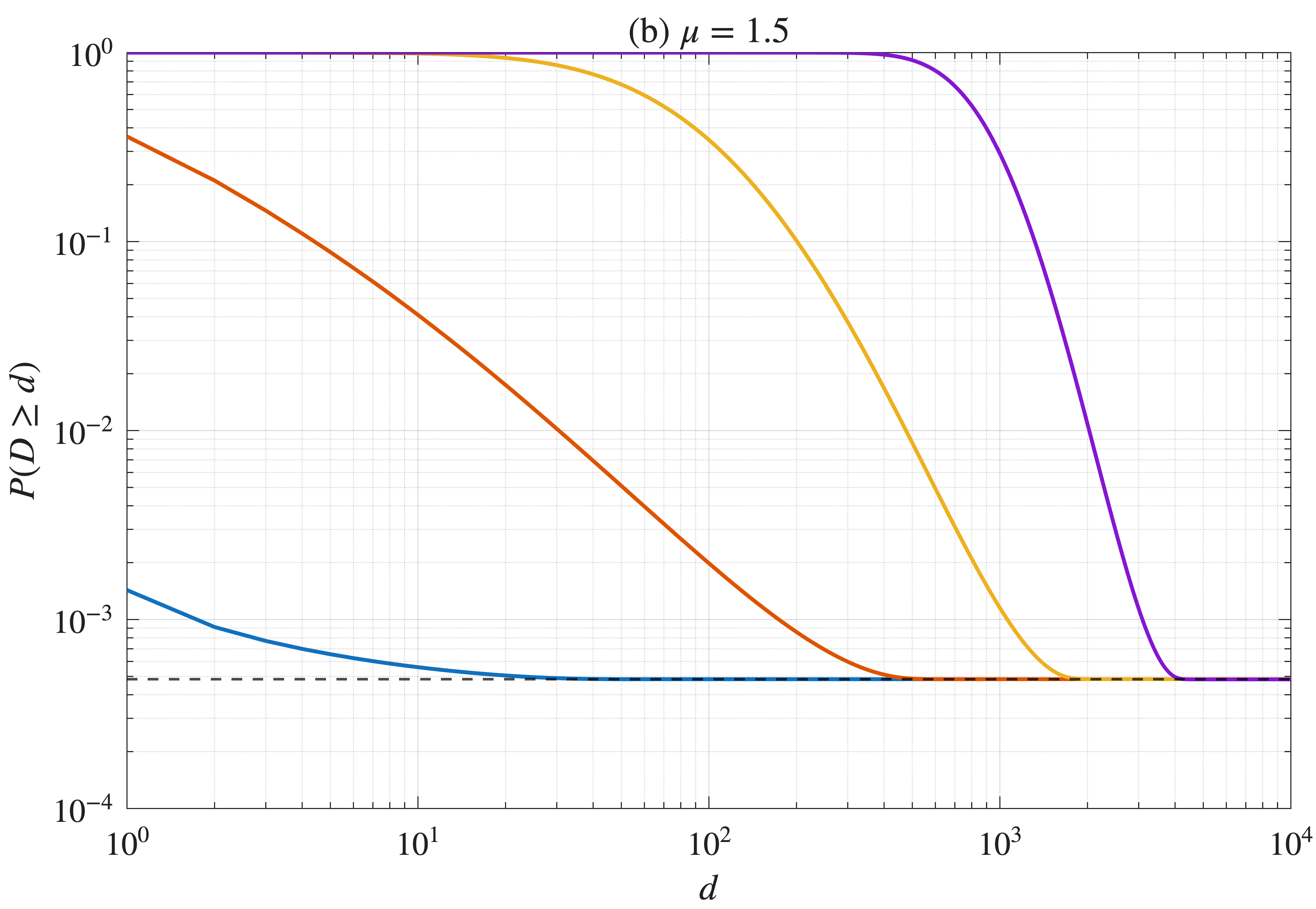}
    \end{subfigure}
    \caption{Cumulative damage exceedance probabilities with (a) \(\mu=1.0\) and (b) \(\mu=1.5\) for varying $\delta[R]$.}
    \label{Fig17}
    \end{figure}

    Fig.~\ref{Fig17} compares the CCDFs of $D_f$ for perfectly brittle ($\mu=1.0$) and finite-ductility ($\mu=1.5$) original Daniels systems under various $\delta[R]$. Although all curves reach the target probability corresponding to $\beta_s=3.3$ at $d=N$, the intermediate damage profiles strongly depend on $\delta[R]$ and $\mu$. An increase in $\delta[R]$ elevates the intermediate damage probability. A wider resistance distribution significantly lowers the initial threshold for local component failures, exposing the system to partial damage under small loads. The resulting profiles indicate a broader range of partial damage states.

    Moreover, a larger $\mu$ mitigates damage accumulation in the shown cases. In the brittle system, the immediate loss of load-carrying capacity transfers load to other components, resulting in abrupt increases in cumulative damage. Conversely, in the ductile system, yielded components retain their plateau resisting forces until ultimate failure, thereby delaying the loss of load-carrying capacity. As $\delta[R]$ increases, the differences between the brittle and finite-ductility CCDFs decrease, and the difference becomes smaller at low damage thresholds.

    These descriptors may inform future extensions of robustness design strategies in EN 1991-1-7 \cite{cen2025eurocode} and the structural integrity requirements in ASCE 7 \cite{american2022minimum}. For example, inverse calibration to the target system reliability could be supplemented by a limit on the event-weighted probability of large non-terminal cascades. Such a criterion would characterize cascade propagation along the loading path and would remain distinct from the system failure probability. Its use for ductility design would require a prescribed loading protocol and validation beyond the current benchmark systems.

    \section{Conclusions}\label{sec5}
    \noindent This paper proposed a comprehensive framework for structural system reliability that bridges the gap between component-level verification and system reliability ($\smash{\beta_s}$), while identifying the limitations of system-level calibration. The proposed framework fundamentally separates system safety into three complementary aspects as $\smash{\beta_s}$, the redundancy factor ($\smash{\eta_R}$), and the intermediate collapse process characterized by the governing order statistic ($k^*$), the cascade size ($\Delta^\mathrm{pre}$), and the load-conditioned cumulative damage ($D_f$). The system-dependent resistance-side factor $\smash{\eta_R}$ iteratively calibrates the design resistance through inverse calibration until $\smash{\beta_s}$ reaches the target. However, calibration to a target $\smash{\beta_s}$ does not constrain intermediate damage or cascade sizes, which require separate characterization through the collapse-process descriptors.

    Various benchmark system analyses demonstrated that $\smash{\eta_R}$ is governed by how components combine and redistribute loads at the system level. For non-redistributive systems, the topology dominated the ordering of $\smash{\eta_R}$, whereas the distributions and correlations influenced the magnitude and tail sensitivity. In Daniels systems, component ductility and load redistribution had additional effects on $\smash{\beta_s}$. It highlights that system redundancy must be comprehensively understood, taking into account topology, distributions, statistical dependencies, ductility, and load redistribution. Furthermore, under conditions of eccentric loading, the equal reliability design (ERD) effectively mitigated the reliability reduction under the equal component design (ECD) by reallocating component mean resistances according to the initial load distribution.

    Most system responses exhibited consistent trends across different system types and parameter variations, such as the number of components ($N$), load variability ($\delta[P]$), and resistance variability ($\delta[R]$). However, perfectly brittle Daniels systems showed a non-monotonic response to $\delta[R]$. For small $\delta[R]$, the system resistance is governed by the initial component failure. An increase in $\delta[R]$ mainly amplifies the left tail of the resistance distribution, thereby reducing $\smash{\beta_s}$. However, as $\delta[R]$ increases further beyond a certain threshold, $k^*$ shifts toward larger values, and the system behavior transitions from series-like to parallel-like.

    To characterize various intermediate collapse processes, $\Delta^\mathrm{pre}$ and $D_f$ were also investigated. In perfectly brittle Daniels systems, the empirical complementary cumulative distribution functions of $\Delta^\mathrm{pre}$ approximately followed a power-law regime with cutoffs shifting toward larger cascades as $\delta[R]$ increased. In the rotatable ECD system, increasing eccentricity generally reduced the sizes observed in the upper tail, while the small cascade distributions remained similar. In ductile systems, the partial collapse activity was decomposed into the ultimate-drop cascade $\Delta_f^\mathrm{pre}$ and the yielding activity $\Delta_y^\mathrm{pre}$. Finite ductility suppressed large ultimate-drop cascades while activating yielding-dominated precursor activity. It suggests that the ultimate-drop process is partially delayed through the ductility-dominated yielding activity.

    Furthermore, the cumulative damage analysis clarified that systems with an identical $\smash{\beta_s}$ can have significantly different intermediate damage profiles. Although inverse calibration fixes the terminal system failure probability, there are no explicit targets on intermediate damage probabilities. Consequently, systems sharing the same target $\smash{\beta_s}$ may diverge substantially in terms of damage initiation, damage accumulation, and collapse mechanisms. Thus, $\smash{\eta_R}$ quantifies the resistance adjustment required for the target $\smash{\beta_s}$, but does not ensure equivalent intermediate damage profiles. Such risks could provide a foundation for the expected loss assessment due to partial damage \cite{baker2008assessment}.

    The results are restricted to the adopted benchmark models with identical component stiffness and idealized redistribution. Future research could extend the proposed framework to more complex structural configurations, including generalized Daniels systems with diverse elasto-plastic behaviors, heterogeneous components, and spatially varying dependence.

    \section*{Acknowledgments}
    \noindent This research is supported by the ReLUIS project  "Sperimentazione delle linee guida per la classificazione e gestione del rischio, la valutazione della sicurezza ed il monitoraggio dei ponti esistenti" and the project "GEOTWINS" (Prog. n. P/120008/02/X72, CUP: B68H23016850005). We also would like to express our deep gratitude to Ing. Roberto Gerussi for inspiring the research.

    \bibliography{RefList}

    \appendix
    \section{Push-down algorithm for rotatable Daniels system}\label{AppenA}
    \noindent For finite ductility $\mu$, the push-down algorithm for the rotatable Daniels system resistance involves the following steps.

    \begin{enumerate}[leftmargin=1.5em]
    \item Initialization: Set $P^{(0)}=0$, $E_0=E_0^*=\{1,\dots,N\}$, and $Y_0=F_0=\emptyset$. Calculate the initial $\{D_i\}_{i\in E_0^*}$ from Eq.~\eqref{Eq14} with $x_{c,E_0^*}=x_c$. The initial active set and its load-share coefficients are updated before increasing the load.

    \item Event detection: Using the current incremental load-share coefficients and displacement increments, evaluate candidate load increments to  (1) (re-)yielding ($i \in E_k$), (2) ultimate failure ($i\in E_k \cup Y_k$), (3) loss of tension (deactivation), or (4) restoration of tension (reactivation). The smallest admissible increment $\Delta P^{(k)}$ is selected, and $P^{(k+1)}=P^{(k)}+\Delta P^{(k)}$ is updated.

    \item State update: At $P^{(k+1)}$, components reaching $\delta_{u,i}$ are transferred irreversibly to $F_{k+1}$. The remaining components are assigned to the elastic or yielded sets according to their current loading state. Previously yielded components undergoing elastic unloading return to the elastic set while retaining their accumulated plastic displacements. Elastic components losing tension are temporarily deactivated and may reactivate when subsequent deformation restores tension. The active elastic components form $E_{k+1}^*$.

    \item Load redistribution: Following a state change, equilibrium is restored at the current external load with the accumulated plastic displacements. State updates and equilibrium calculations are repeated until no further changes occur or equilibrium cannot be recovered. Before loading resumes, the incremental coefficients are recalculated using Eq.~\eqref{Eq14}.

    \item Resistance evaluation: Steps 2--4 are repeated until equilibrium cannot be recovered or additional external load cannot be supported. If Eq.~\eqref{Eq14} is undefined, equilibrium and deformation compatibility are assessed directly.
    \end{enumerate}

    \section{Exact and approximate reference solutions}\label{AppenB}
    \renewcommand{\theequation}{B\arabic{equation}}
    \noindent To provide baselines for the simulation-based methods, the analytical and moment-based approximate solutions are summarized. The resistance vector $\boldsymbol{R}=[R_1,\dots,R_N]\tr$ with the common correlation coefficient $\rho_R$ is characterized by the $N \times 1$ mean vector $\boldsymbol{\mu}_{\boldsymbol{R}}$, the $N\times N$ covariance matrix $\boldsymbol{\Sigma}_{\boldsymbol{RR}}$, and the $N \times N$ correlation matrix $\mathbf{R}_{\boldsymbol{RR}}$ as
    \begin{equation}\label{Eqb1} \boldsymbol{\mu}_{\boldsymbol{R}}=\E{R}\mathbf{1},\qquad\boldsymbol{\Sigma}_{\boldsymbol{RR}}=\sigma_R^2\mathbf{R}_{\boldsymbol{RR}},\qquad\mathbf{R}_{\boldsymbol{RR}}=\begin{bmatrix}1&\rho_R&\dots&\rho_R\\\rho_R&1&\dots&\rho_R\\\vdots&\vdots&\ddots&\vdots\\\rho_R&\rho_R&\dots&1\end{bmatrix}, \end{equation}
    where $\mathbf{1}$ is the $N \times 1$ vector of ones.

    \begin{itemize}[leftmargin=1.5em]
    \item Series and parallel systems: Assuming that $P$ and $\boldsymbol{R}$ follow lognormal distributions, the logarithmic safety margin vector $\boldsymbol{G}_{\ln}=[\ln R_1-\ln P,\ldots,\ln R_N-\ln P]\tr$ follows a multivariate normal distribution, and can be transformed into the standard Gaussian vector $\boldsymbol{Z}_{\ln}\sim\mathcal{N}(\boldsymbol{0},\mathbf{R}_{\boldsymbol{Z_{\ln}Z_{\ln}}})$, where $Z_{\ln,i}=(\ln R_i - \ln P)/{\sqrt{\ln{[(1+\delta[R]^2)(1+\delta[P]^2)]}}}-(\beta_c)_\text{Lognormal}$, $\boldsymbol{0}$ is the $N \times 1$ zero-column vector, and $\mathbf{R}_{\boldsymbol{Z_{\ln}Z_{\ln}}}$ is the $N \times N$ correlation matrix of $\boldsymbol{Z}_{\ln}$ as
    \begin{equation}\label{Eqb2} \mathbf{R}_{\boldsymbol{Z_{\ln}Z_{\ln}}}=\begin{bmatrix}1&\rho_{Z_{\ln}}&\dots&\rho_{Z_{\ln}}\\\rho_{Z_{\ln}}&1&\dots&\rho_{Z_{\ln}}\\\vdots&\vdots&\ddots&\vdots\\\rho_{Z_{\ln}}&\rho_{Z_{\ln}}&\dots&1\end{bmatrix}, \end{equation}
    where $\rho_{Z_{\ln}}={\ln{[(1+\rho_R\delta[R]^2)(1+\delta[P]^2)]}}/{\ln{[(1+\delta[R]^2)(1+\delta[P]^2)]}}$. Then, $\left(\beta_s\right)_\text{series}$ and $\left(\beta_s\right)_\text{parallel}$ are respectively evaluated via multivariate normal integration \cite{genz1992numerical} as
    \begin{gather}
    \left(\beta_s\right)_\text{series}=\Phi^{-1}\left(\Phi_N\left(\left(\beta_c\right)_\text{Lognormal}\cdot\mathbf{1},\mathbf{R}_{\boldsymbol{Z_{\ln}Z_{\ln}}}\right)\right), 
    \label{Eqb3}\\
    \left(\beta_s\right)_\text{parallel}=-\Phi^{-1}\left(\Phi_N\left(-\left(\beta_c\right)_\text{Lognormal}\cdot\mathbf{1},\mathbf{R}_{\boldsymbol{Z_{\ln}Z_{\ln}}}\right)\right),
    \label{Eqb4}
    \end{gather}
    where $\Phi_N(\cdot)$ is the $N$-variate standard Gaussian CDF. For the random variables with a positive equicorrelation coefficient $\rho$, $\Phi_N(\cdot)$ can be analytically reduced to a single-dimensional integral using the Dunnett-Sobel formula \cite{dunnett1955approximations,song2009system} as
    \begin{equation}\label{Eqb5} \Phi_N(\beta\cdot\mathbf{1},\mathbf{R})=\int_{-\infty}^{\infty}\phi(u)\left[\Phi\left(\frac{\beta-\sqrt{\rho}u}{\sqrt{1-\rho}}\right)\right]^Ndu \end{equation}
    where $\phi(\cdot)$ is the standard Gaussian PDF.

    \item Ideally ductile Daniels systems: Since the average resistance $\bar{R}=\sum_{i=1}^N R_i/N$ is generally not lognormally distributed, it is approximated by an equivalent lognormal variable $\tilde{R}$ with the same two moments \cite{fenton1960sum} as
    \begin{equation}\label{Eqb6} \E{\bar{R}}=\E{\tilde{R}}=\frac{\mathbf{1}\tr\boldsymbol{\mu}_{\boldsymbol{R}}}{N}=\E{R},\qquad\var{\bar{R}}=\var{\tilde{R}}=\frac{\mathbf{1}\tr\boldsymbol{\Sigma}_{\boldsymbol{RR}}\mathbf{1}}{N^2}=\frac{1+(N-1)\rho_R}{N}\sigma_R^2. \end{equation}

    $\left(\beta_s\right)_\text{Daniels}$ is then approximated as
    \begin{equation}\label{Eqb7} \left(\beta_s\right)_\text{Daniels}\approx\frac{\ln{\left(\frac{\E{\tilde{R}}\sqrt{1+\delta[P]^2}}{\E{P}\sqrt{1+\delta[\tilde{R}]^2}}\right)}}{\sqrt{\ln\left[(1+\delta[\tilde{R}]^2)(1+\delta[P]^2)\right]}}, \end{equation}
    where the equivalent CV of $\tilde{R}$ is given as $\delta[\tilde{R}]=\delta[\bar{R}]=\sqrt{\frac{1+(N-1)\rho_R}{N}}\delta[R]$. The lognormal approximation $\tilde{R}$ matches the first two moments of $\bar R$, but cannot capture its higher moments or lower tail. The resulting tail discrepancy can lead to significant errors in $\left(\beta_s\right)_\text{Daniels}$.
    \end{itemize}

    \section{Derivation of Daniels system resistance and cascade-size scaling}\label{AppenC}
    \AtBeginEnvironment{figure}{\renewcommand{\thefigure}{C\arabic{figure}}}
    \setcounter{figure}{0}
    \renewcommand{\theequation}{C\arabic{equation}}
    \noindent For a finite Daniels system with $N$ perfectly brittle components, the normalized system resistance, $R_N$, follows from Eq.~\eqref{Eq7} as 
    \begin{equation}\label{Eqc1} R_N=\frac{\left(R_\text{sys}\right)_\text{brittle}}{N}=\max_{i\in[1,N]} \left[R_{(i)}\left(1-\frac{i-1}{N}\right)\right]. \end{equation}

    A mean-field approximation for equal-load-sharing fiber-bundle models \cite{hemmer1992distribution, kloster1997burst, pradhan2010failure} provides an asymptotic interpretation of Eq.~\eqref{Eqc1}. For independent and identically distributed component resistances, the number of surviving components with $R_i\ge p$ is denoted by $N_{\mathrm{s}}(p)$. For a given $p$, $N_\mathrm{s}(p)\sim\mathrm{Bi}\left(N,\,1-F_R(p)\right)$, and the normalized system resistance $R_N(p)=pN_\mathrm{s}(p)/N$ admits the Gaussian approximation as
    \begin{equation}\label{Eqc2} R_N(p)\sim\mathcal{N}\left(p\left[1-F_R(p)\right],\frac{p^2}{N}F_R(p)\left[1-F_R(p)\right]\right). \end{equation}

    $R_N(p)$ converges to the deterministic mean-field curve $\bar R(p)=p[1-F_R(p)]$ as $N\to \infty$. However, it is notable that these expressions apply to the brittle equal-load-sharing model and are not applicable to correlated resistances or unequal-load-sharing.

\begin{figure}[htbp]
    \centering
        \includegraphics[width=0.95\linewidth]{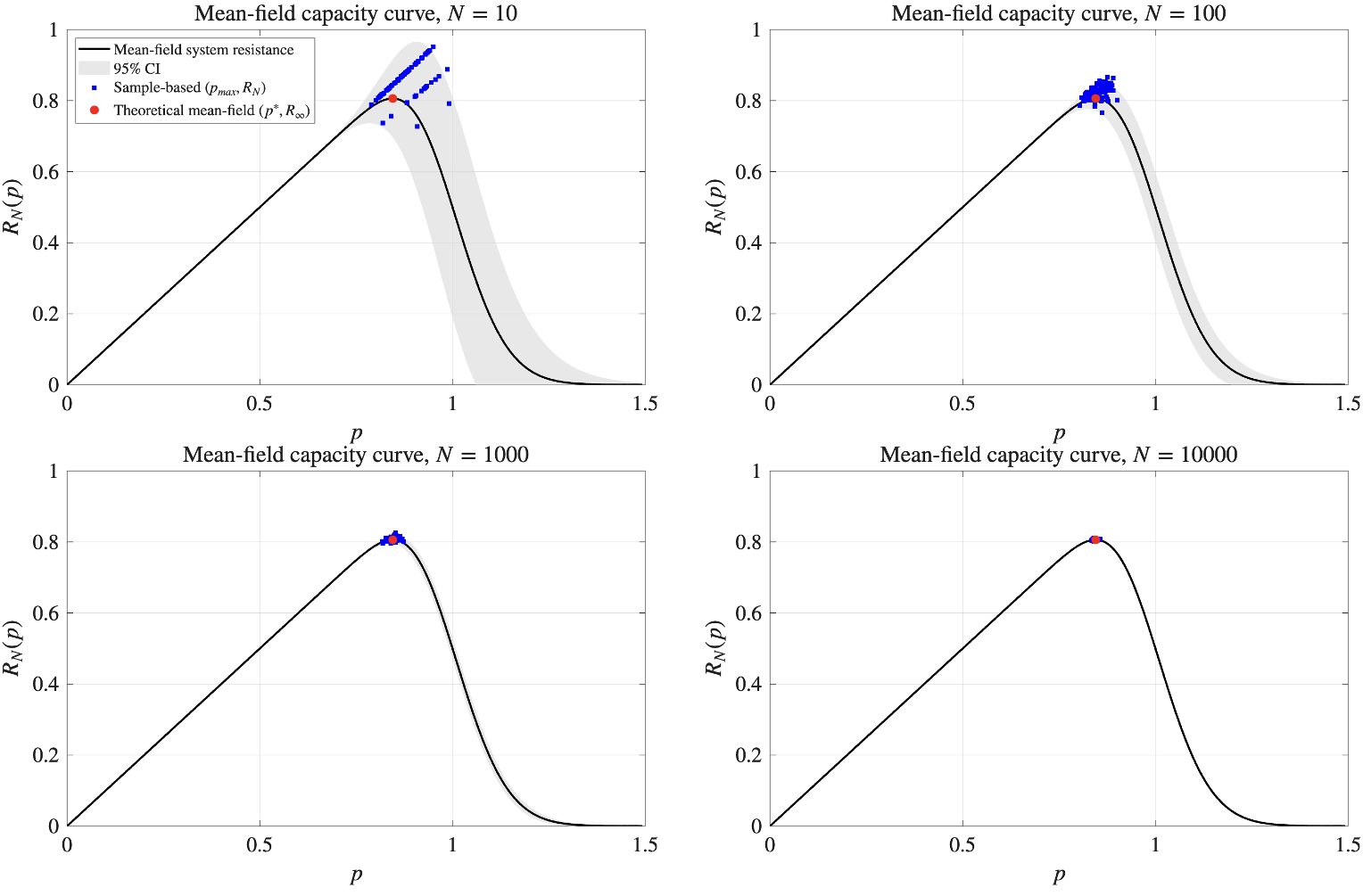}
    \caption{Mean-field capacity curve and finite-system peak capacities for different $N$.}
    \label{FigC}
    \end{figure}

    For $R_i\sim\mathcal{LN}(\mu_{\ln R}, \sigma_{\ln R}^2)$, Eq.~\eqref{Eqc2} is given as $R_N(p)\sim\mathcal{N}\left(p\Phi(-z(p)),\frac{p^2}{N}\Phi(z(p))\Phi(-z(p))\right)$, where $z(p)=(\ln p-\mu_{\ln R})/\sigma_{\ln R}$. Assuming a unique maximum, the critical component load is defined as $p^*=\arg\max_p \left[p\Phi(-z(p))\right]$, and can be obtained from $\frac{d}{dp}\left\{p\Phi(-z(p))\right\}=\Phi(-z^*)-\phi(z^*)/\sigma_{\ln R}=0$, where $z^*=z(p^*)=(\ln p^*-\mu_{\ln R})/{\sigma_{\ln R}}$. Since the condition does not admit an analytical solution, $z^*$ is obtained numerically. For finite but large $N$, the normalized load at the mean-field critical load $R_N^*=R_N(p^*)$ can be approximated as
    \begin{equation}\label{Eqc3} R_N^*\sim\mathcal{N}\left(R_\infty,\frac{(p^*)^2}{N}\Phi(z^*)\Phi(-z^*)\right), \end{equation}
    where $R_\infty=p^*\Phi(-z^*)$ is the mean-field system resistance. As $N$ increases, $R_N^*$ becomes concentrated around $R_\infty$, with asymptotically Gaussian fluctuations and variance proportional to $N^{-1}$. Fig.~\ref{FigC} compares the sample peak pairs $(p_{\max},R_N)$ (blue points) with the mean-field peak $(p^*,R_{\infty})$ (red points). Each peak point aligns along a line through the origin with slope $1-(i-1)/N$ (refer to Eq.~\eqref{Eqc1}), whose pattern becomes more pronounced for smaller $N$.

    The critical load $p^*$ also provides the scaling behaviors of $\Delta^\text{pre}$ in Section~\ref{sec41}. Under quasi-static force-controlled loading, equal load-redistribution can be approximated locally by a branching process with Poisson offspring of mean $\nu(p)=pf_R(p)/[1-F_R(p)]$ \cite{kloster1997burst,aldous1998tree}. Since $\bar{R}'(p)=[1-F_R(p)][1-\nu(p)]$, the criticality condition $\bar{R}'(p^*)=0$ is equivalent to $\nu(p^*)=1$. The cascade size, including the initiating failure, is the total progeny of this process, equivalently the first-passage time of the active-failure queue to zero \cite{harris1963theory,hansen1994burst,sornette2006critical}. Under the Poisson branching approximation, the conditional probability mass function (PMF) and its asymptotic form obtained using Stirling’s formula \cite{robbins1955remark} are given as
    \begin{equation}\label{Eqc4} \Prob{\Delta^\text{pre}=t|p}\approx\frac{(\nu t)^{t-1}\exp(-\nu t)}{t!}\approx\frac{t^{-3/2}}{\nu\sqrt{2\pi}}\exp(-t[\nu-1-\ln\nu]). \end{equation}

    As $p\to p^*$, $\nu$ converges to one, so Eq.~\eqref{Eqc4} reduces to the critical $t^{-3/2}$ form. On the stable precritical branch $\nu<1$. Defining $\varepsilon=1-\nu$, the Taylor expansion $(\nu-1-\ln\nu)=\varepsilon^2/2+O(\varepsilon^3)$ gives the near-critical form of a power-law with an exponential cutoff as
    \begin{equation}\label{Eqc5} \Prob{\Delta^\text{pre}=t|p}\propto  t^{-3/2}\exp\left(-\varepsilon^2t/2\right). \end{equation}

    The distribution accumulated over the pre-collapse loading path also depends on the rate of cascade initiation. The expected number of non-terminal cascades of size $t$ is denoted by $D(t)$. The initiation density of the cascade is $Nf_R(p)(1-\nu)$, because each sub-critical cascade contains an average of $1/(1-\nu)$ failures \cite{kloster1997burst}. Near the maximum, Taylor expansion gives $\varepsilon\approx \nu'(p^*)(p^*-p)$ and the normalized $D(t)/N$ follows as
    \begin{equation}\label{Eqc6} \frac{D(t)}{N}\approx\int_0^{p^*}f_R(p)(1-\nu)\Prob{\Delta^\text{pre}=t|p}dp\propto t^{-3/2}\int_0^{p^*} (p^*-p)\exp\left(-\frac{[\nu'(p^*)(p^*-p)]^2t}{2}\right)dp\propto t^{-5/2}. \end{equation}
    Eq.~\eqref{Eqc6} gives the event-weighted PMF $\Prob{\Delta^{\mathrm{pre}}=t}\propto t^{-5/2}$, whose CCDF is obtained by summation as
    \begin{equation}\label{Eqc7} \Prob{\Delta^{\mathrm{pre}}\ge d}=\sum_{t=d}^{\infty}\Prob{\Delta^{\mathrm{pre}}=t}\propto d^{-3/2}. \end{equation}

    Eq.~\eqref{Eqc7} provides the asymptotic reference for the brittle equal-load-sharing case in Fig.~\ref{Fig15}(a). However, the finite system size and exclusion of the terminal cascade can limit the range of this scaling.
\end{document}